\documentclass[a4paper,11pt]{article}
\pdfoutput=1

\usepackage[T1]{fontenc}
\usepackage[utf8]{inputenc}
\usepackage{xcolor}
\usepackage{jcappub}
\usepackage{bm}
\usepackage{booktabs}
\usepackage{subcaption}
\usepackage[section]{placeins}
\usepackage{algorithm}
\usepackage{algpseudocode}

\title{\boldmath Differentiable forward modelling for field-level inference in Stage~IV weak lensing surveys}

\author[a,1]{Wassim Kabalan,\note{Corresponding author.}}
\author[b]{Fran\c{c}ois Lanusse,}
\author[a]{Alexandre Boucaud,}
\author[b]{and Natalia Porqueres}

\affiliation[a]{Universit\'e Paris Cit\'e, CNRS, Astroparticule et Cosmologie,\\F-75013 Paris, France}
\affiliation[b]{Universit\'e Paris-Saclay, Universit\'e Paris Cit\'e, CEA, CNRS, AIM,\\91191 Gif-sur-Yvette, France}

\emailAdd{wassim@apc.in2p3.fr}

\abstract{
Field-level inference extracts the full information content of the cosmological fields, including the non-Gaussian features that the two-point function cannot capture.
To fully exploit the non-Gaussian information in cosmic shear analysis, we need a forward model that resolves non-linear scales over a full survey volume.
Such differentiable forward models exist, but they simulate only small volumes and produce flat-sky projections.
In this work, we present a differentiable hierarchical forward model for Stage~IV cosmic shear, built on \textsc{JaxPM} and \textsc{jaxDecomp}, which we extend to a distributed gravity solver with a spherical lightcone and a lensing model through \textsc{jax-healpy}.
A full lightcone simulation on a $4096^3$ mesh runs in under $80$\,s on $512$ GPUs.
We compare our forward model against the CosmoGridV1 simulations used in the DES~Y3 simulation-based analysis.
Our forward model reproduces the convergence power spectra of the second and third DES~Y3 source bins within $8\%$ up to $\ell \approx 225$ and $300$.
We also demonstrate this forward model on the reconstruction of initial conditions over a $1200^3$ initial density mesh, with DES~Y3-like convergence maps as the observable.
Through this work, we provide a forward model that can be used for inference from real Stage~IV survey data, with the performance and scalability that these surveys require.
The model is differentiable end-to-end and compatible with gradient-based samplers such as NUTS and MCLMC.
The code is publicly available at \url{https://github.com/DifferentiableUniverseInitiative/jax-fli}.
}

\keywords{weak gravitational lensing, cosmological simulations, Bayesian reasoning, statistical sampling techniques}

\begin{document}
\maketitle
\flushbottom

\section{Introduction}
\label{sec:intro}

Weak gravitational lensing by the large-scale structure distorts the images of distant galaxies.
This distortion is represented by the cosmic shear, which is one of the most powerful probes of the projected distribution of the total matter between the source galaxies and the observer \citep{Kaiser1993,Schneider2006}.
The cosmic shear also probes the growth of structure and can be used to constrain the matter density $\Omega_{\rm m}$ and the amplitude of matter fluctuations $\sigma_8$.
Stage~III surveys have measured cosmic shear over thousands of square degrees, with the Dark Energy Survey \citep{Troxel2018,Amon2022,Secco2022}, the Kilo-Degree Survey \citep{Asgari2021}, and the Hyper Suprime-Cam survey \citep{Hikage2019,Hamana2020,Li2023,Dalal2023}.
Current Stage~IV surveys, such as Euclid \citep{Laureijs2011} and the Rubin Observatory Legacy Survey of Space and Time \citep{Ivezic2019}, are mapping the shear field over a large fraction of the sky.
With a larger area and a higher density of source galaxies than Stage~III \citep{Laureijs2011,Mandelbaum2018}, these surveys reduce both the sample variance and the shape noise, and they measure the shear field down to smaller angular scales, deeper in the non-linear regime.

Standard cosmic shear analyses compress the shear field into two-point statistics, the angular power spectrum \citep{Hikage2019,Asgari2021} or the shear correlation functions \citep{Troxel2018,Hamana2020,Amon2022,Secco2022}.
On small scales, gravitational collapse makes the matter field non-Gaussian, and the two-point statistics discard the information that lies beyond the Gaussian part of the field \citep{Bernardeau1997,JainSeljak1997,TakadaJain2003}.
Higher-order statistics recover part of this information, with the third- and higher-order correlation functions \citep{TakadaJain2002,Pen2003,Jarvis2004,Bernardeau2005,KilbingerSchneider2005,Semboloni2011,vanWaerbeke2013,Fu2014,Jung2021}, peak counts \citep{JainvanWaerbeke2000,DietrichHartlap2010,Maturi2011,Petri2013,LinKilbinger2015,Liu2015,Kacprzak2016,Peel2017,Fluri2018b,Martinet2018,Shan2018,HarnoisDeraps2021}, the lensing probability distribution function \citep{Boyle2021,Martinet2021}, and shear clipping \citep{Giblin2018}.
Although these methods go beyond two-point statistics, they are still summary statistics of the shear field, and they do not always capture the full information of the field.

A summary statistic can be physically motivated, such as the starlet $\ell_1$-norm of convergence maps \citep{Ajani2021}, or learned to be optimal \citep{Charnock2018}.
Physically motivated statistics are interpretable, and learned statistics approach an optimal compression of the field, from MOPED for a Gaussian likelihood \citep{Heavens2000} to neural networks for non-Gaussian fields \citep{Charnock2018,Gupta2018,Fluri2018a,Ribli2019,Jeffrey2021}, with a statistic that is harder to interpret.
Hybrid summaries combine a physical statistic with a learned complement that recovers the remaining information \citep{MakinenWL2024,Makinen2024}, and sufficient statistics for convergence maps can be built from the starlet $\ell_1$-norm \citep{Tersenov2026}.
Learned and hybrid summary statistics are used in simulation-based inference, where the posterior is learned from pairs of parameters and observables generated by an implicit simulator \citep{Jeffrey2024}, with new initial conditions drawn for every simulation, so that the learned posterior is marginalised over them.
Explicit field-level inference works on the full field instead of a summary statistic.
With the explicit inference approach, we compare the model with the observed data directly in the data space, through a simulator of the observables, and infer the initial conditions jointly with the cosmology instead of marginalising over them.

The \textsc{BORG} framework introduced explicit field-level inference for galaxy surveys \citep{Jasche2013,Lavaux2019,JascheLavaux2019}.
\textsc{BORG} has been extended to cosmic shear \citep{Porqueres2021}, including intrinsic alignments and baryonic effects \citep{Porqueres2023}, and to the joint sampling of the cosmological parameters with the field \citep{Porqueres2022}.
On the same simulated data, the field-level analysis gives marginal uncertainties on $\Omega_{\rm m}$ and $\sigma_8$ up to five times smaller than a power spectrum analysis \citep{Porqueres2022}.
The posterior has as many dimensions as there are voxels in the initial conditions.
Gradient-based samplers such as Hamiltonian Monte Carlo \citep{Duane1987,Neal2011}, the No-U-Turn Sampler \citep{Hoffman2011}, and microcanonical Langevin Monte Carlo (MCLMC) \citep{Robnik2022,Bayer2023} can efficiently explore these high-dimensional posteriors by using the gradients of the forward model \citep{Betancourt2017}.
The sampler evaluates the forward model and these gradients at every step, so the forward model must be differentiable.
Explicit field-level inference is therefore built on differentiable forward models.

The cosmic shear applications of \textsc{BORG} evolve the matter with LPT on grids of $64\times64\times128$ to $128\times128\times256$ voxels, in flat-sky boxes of up to $1\times1\times4.5\,{\rm Gpc}/h$ \citep{Porqueres2021,Porqueres2022,Porqueres2023}.
At a resolution of about $14\,{\rm Mpc}/h$ \citep{Porqueres2022}, a particle mesh \citep{Hockney1988,Feng2016}, which \textsc{BORG} also includes \citep{JascheLavaux2019}, does not resolve scales beyond the quasi-linear regime, so LPT is sufficient there \citep{Tassev2013}.
Field-level sampling has been demonstrated in periodic boxes of up to $64^3$ voxels with LPT and microcanonical Langevin Monte Carlo \citep{Bayer2023}, and of up to $128^3$ voxels with a particle mesh in a benchmark of field-level samplers \citep{SimonOnfroy2025}.
Field-level lensing inference has been demonstrated on simulated flat-sky patches of $8\times5\,{\rm deg}^2$ with Gaussian and log-normal priors \citep{Zhou2024}.
Omori et al.~\citep{Omori2026} extend these demonstrations to a $10\times10\,{\rm deg}^2$ field with $144\times144\times384$ particles and a force mesh refined by a factor of $3$, on a single GPU.
Both demonstrations model a small patch of the sky in the flat-sky approximation, and the resolution required for an accurate simulation of a survey volume in the non-linear regime exceeds the memory of a single GPU.
A Stage~IV analysis therefore requires a forward model on the curved sky, over the full survey volume, at a resolution an order of magnitude finer than the $14\,{\rm Mpc}/h$ of the \textsc{BORG} lensing analyses.
The roadmap of the LSST Dark Energy Science Collaboration identifies the computational demands of simulating survey-sized volumes in a differentiable way as the main obstacle to field-level inference at LSST scale \citep{LSSTDESC2026}.

Several implementations of a differentiable particle mesh exist.
\textsc{FlowPM} \citep{Modi2021} is a scalable implementation of the particle mesh, distributed over several GPUs with \textsc{Mesh-TensorFlow} \citep{Shazeer2018}, which has since been archived.
\textsc{pmwd} \citep{Li2022,Li2024} and \textsc{DISCO-DJ}~II \citep{List2025} compute the gradient with an adjoint that is constant in memory with respect to the number of time steps, and \textsc{DISCO-DJ}~II implements the BullFrog integrator \citep{Rampf2025}.
Both codes obtain the gradients through automatic differentiation in \textsc{JAX} \citep{Bradbury2018}, but they are limited to a single GPU, and thus they are not scalable.
\textsc{FlowPM} has been extended to lensing lightcones in the Born approximation \citep{Bartelmann2001,Schneider2006}, on a single GPU with $128^3$ particles and flat-sky maps of $5\times5\,{\rm deg}^2$ \citep{Lanzieri2023}.
Full-sky lightcones at survey scale exist in simulation suites such as HalfDome \citep{Bayer2025}, with $6144^3$ particles evolved in a $3.75\,{\rm Gpc}/h$ box with FastPM \citep{Feng2016}, and CosmoGridV1 \citep{Kacprzak2023}, run with \textsc{pkdgrav3} \citep{Potter2017}.
Simulation-based analyses of survey data are trained on such simulations \citep{Jeffrey2024}, which are not differentiable, whereas explicit field-level inference requires a differentiable forward model, for the gradient-based samplers described above.

In this paper, we build the first forward model for Stage~IV cosmic shear that is differentiable and scalable, with the lightcone projected on the curved sky.
CosmoGridV1 used about $750\,000$ GPU node hours for its $20\,100$ simulations \citep{Kacprzak2023}, about $37$ node hours per simulation of $832^3$ particles, and our model produces a lightcone on a $4096^3$ mesh in $78.6$\,s on $512$ GPUs (Section~\ref{sec:perf-forward}).
The speed and scalability that our forward model provides make it suitable for simulation-based inference, and its gradients make it suitable for explicit field-level inference.
The model works by evolving a realisation of the initial density field with a particle mesh based on \textsc{JaxPM}\footnote{\url{https://github.com/DifferentiableUniverseInitiative/JaxPM}}, split across GPUs with \textsc{jaxDecomp} \citep{Kabalan2026}, taking snapshots of the particles at the redshifts of the shells, painting them onto spherical shells with \textsc{jax-healpy} \citep{Chanial2026}, and integrating the tomographic convergence and shear in the Born approximation.
We provide two adjoint methods for the gradient of the maps with respect to the initial conditions.
The first is a reverse adjoint that accumulates the gradients through the distributed lightcone, and the second is a checkpointed adjoint, with the recursive checkpointing scheme of \textsc{Equinox} \citep{Kidger2021,Stumm2010,Wang2009}.

\begin{figure}[!htbp]
\centering
\includegraphics[width=\textwidth]{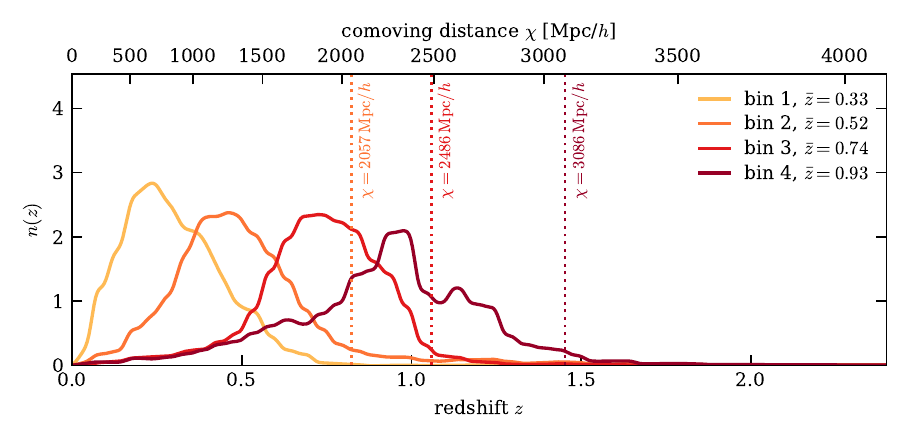}
\caption{\label{fig:depth}Redshift distributions $n(z)$ of the four DES~Y3 source bins \citep{Myles2021}, with the comoving distance $\chi$ on the upper axis at the CosmoGridV1 cosmology.
The legend gives the mean redshift $\bar z$ of each bin.
For bins 2, 3, and 4, a dotted line in the colour of the bin marks the effective end of the bin, the last redshift at which $n(z)$ reaches $10\%$ of the peak, and gives the comoving distance at that redshift.
A full-sky box centred on the observer must span at least twice this comoving distance, $5000\,{\rm Mpc}/h$ for the first three bins and $6171\,{\rm Mpc}/h$ with the fourth.}
\end{figure}

We validate the forward model against simulations used in the analysis of real survey data.
The DES~Y3 simulation-based analysis \citep{Jeffrey2024} trained its neural compression on the Gower Street simulations and checked it against CosmoGridV1 \citep{Kacprzak2023}, two suites run with \textsc{pkdgrav3} \citep{Potter2017}.
We use CosmoGridV1 as the reference and determine down to which angular scale the forward model matches it.
The four DES~Y3 source bins \citep{Myles2021} determine the depth that a full-sky forward model must reach (Figure~\ref{fig:depth}).

This paper is organised as follows.
We describe the forward model in Section~\ref{sec:fm} and its gradient in Section~\ref{sec:grad}, and measure the cost of both on up to $512$ GPUs in Section~\ref{sec:perf}.
In Section~\ref{sec:results}, we calibrate the numerical choices of the model and compare the resulting shells and maps with CosmoGridV1.
As a demonstration of the inference, we reconstruct the initial conditions from mock DES~Y3 convergence maps with a 2LPT version of the forward model in Section~\ref{sec:map}.
We conclude in Section~\ref{sec:conclusions}.

\section{Explicit field-level forward model for weak lensing}
\label{sec:fm}

\begin{figure}[!htbp]
\centering
\includegraphics[width=\textwidth]{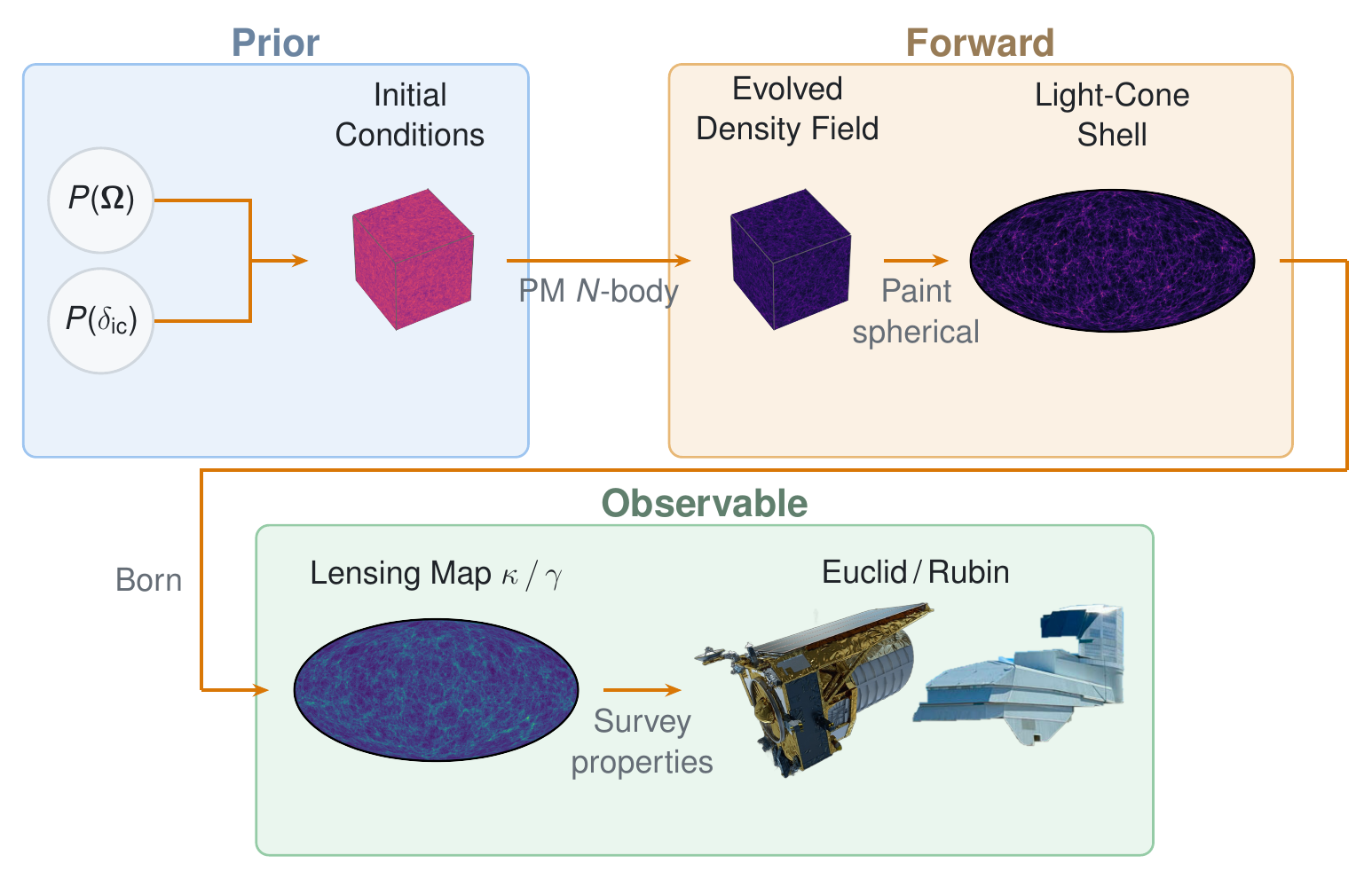}
\caption{\label{fig:pipeline}The forward model from the priors to the observable.
In the \emph{Prior} box, a cosmology is drawn from $P(\bm\Omega)$ and an initial density field from $P(\delta_{\rm ic})$, as white noise coloured by the power spectrum at that cosmology, to form one realisation of the initial conditions.
In the \emph{Forward} box, the initial conditions are evolved with the particle-mesh $N$-body solver and painted onto lightcone shells around the observer.
In the \emph{Observable} box, the shells are integrated along the line of sight in the Born approximation to obtain the tomographic convergence $\kappa$ and shear $\gamma$ maps, with survey properties matching those of Euclid or Rubin.
Every step is differentiable, so the gradient of the maps with respect to the initial conditions propagates back along the chain.}
\end{figure}

In this section, we describe the forward model implemented for explicit field-level inference from cosmic shear.
The inputs of the model are the cosmological parameters of interest and one realisation of the initial conditions, and the outputs are the tomographic convergence and shear maps, to be compared against the observed maps (Figure~\ref{fig:pipeline}).
The latent variable of the model is a white-noise field $\bm\epsilon$, with one standard normal variable per mesh cell, sampled to produce the initial density field.
We colour this white noise in Fourier space by the square root of the linear matter power spectrum $P(k; \bm\Omega)$, computed with \textsc{jax-cosmo} \citep{Campagne2023} at the cosmological parameters $\bm\Omega$, to obtain the initial density contrast $\delta_{\rm ic}$.
The standard normal prior on $\bm\epsilon$ thus defines a Gaussian prior on $\delta_{\rm ic}$ with power spectrum $P(k; \bm\Omega)$.
We evolve this initial density field with a particle mesh distributed over many GPUs, take snapshots of the evolved matter, and paint them onto spherical shells around the observer.
These shells form the lightcone.
We integrate the shells along the line of sight in the Born approximation to obtain the convergence maps, and from these the shear maps.
Every stage is written in \textsc{JAX} \citep{Bradbury2018}, and the gradients are computed with automatic differentiation and with the custom adjoints described in Section~\ref{sec:grad}.
The calibration of the numerical parameters of the simulation, the width of the halo region, the integrator and its number of steps, and the shell spacing, is explored in Section~\ref{sec:results}.

\subsection{Gravity solver}
\label{sec:fm-pm}

\paragraph{Lagrangian perturbation theory.}
The particles start on a uniform grid with one particle per cell.
We displace them with either first-order Lagrangian perturbation theory (LPT), the Zel'dovich approximation \citep{Zeldovich1970}, or second-order LPT (2LPT), which adds the correction from the tidal field \citep{Bernardeau2002}.
Applied to the particles at the scale factor of each shell, 2LPT alone provides a lightcone model that is valid on linear scales, and we use this model for the demonstration of Section~\ref{sec:map}.
However, to reach the non-linear regime, we must model the gravitational interaction with the particle-mesh scheme described in the next paragraph.
This scheme is applied to the particles after they have been displaced with LPT to an early scale factor $a_{\rm i}$.

\paragraph{Particle mesh.}
Gravity acts on the particles through the peculiar potential $\Phi$, sourced by the matter overdensity $\delta_m$ through the Poisson equation $\nabla^2\Phi = \tfrac{3}{2} H_0^2\,\Omega_m\,\delta_m / a$, with $H_0$ the Hubble constant and $\Omega_m$ the matter density parameter.
At each step, we paint the particles onto the mesh with cloud-in-cell (CIC) weights, solve for the potential with fast Fourier transforms (FFT), and interpolate the force back to the particles with the same weights \citep{Hockney1988}.
The smallest scale that a particle mesh can resolve is limited by the cell size $\Delta x$.
At the volume of a lensing survey, the mesh required to resolve the non-linear scales accurately exceeds the memory of a single GPU, so the mesh must be distributed over many GPUs.

\begin{figure}[!htbp]
\centering
\includegraphics[width=0.9\textwidth]{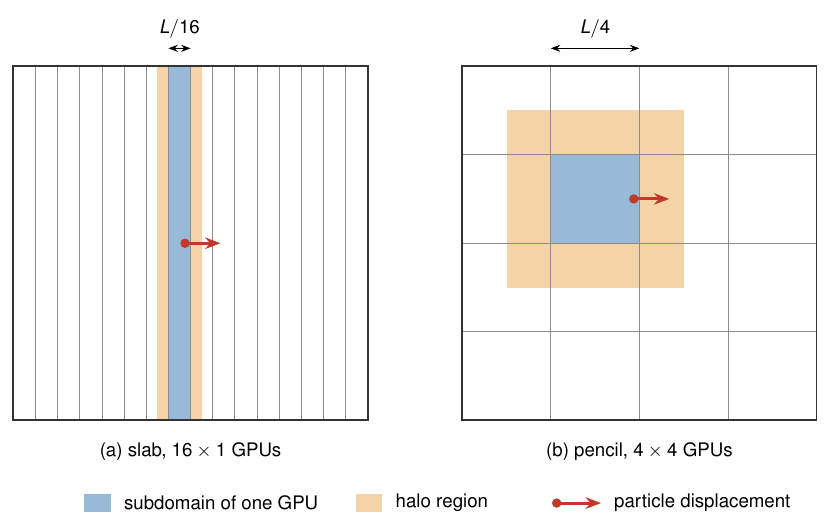}
\caption{\label{fig:decomposition}Slab (a) and pencil (b) decompositions of the mesh over $16$ GPUs, drawn at the same scale in the plane of the split axes.
In each panel, one subdomain (blue) is shown with its halo region (orange), at half a subdomain on each side of every split axis.
The same particle displacement (red arrow) ends beyond the slab halo region and inside the pencil halo region, since a pencil subdomain is four times thicker than a slab subdomain along the axis split by the slab.}
\end{figure}

\paragraph{Distribution.}
The components of the particle mesh that require communication between GPUs are the FFT and the halo exchange between neighbouring subdomains, which we explain in this section and which are implemented in our previous work, \textsc{jaxDecomp} \citep{Kabalan2026}.
In \textsc{jaxDecomp}, we split the mesh into subdomains and assign to each GPU one subdomain, together with the particles of the corresponding block of the initial density field.
In a slab decomposition, we split the mesh along one axis over all GPUs, and in a pencil decomposition, along two axes over $p_x \times p_y$ GPUs.
We compute the forces globally with distributed FFTs and evolve the particles of each GPU independently within a single step, keeping every particle on its GPU for the whole simulation.
To allow particles to deposit their mass in neighbouring subdomains, we pad each subdomain with a ghost zone, a band of extra cells on both sides of the subdomain along each split axis, which we call the halo region from now on.
The particles near the edge of a subdomain then deposit part of their mass in the halo region and interpolate their force from the same cells.
After painting, we add the density of the halo region to the cells of the neighbouring subdomain, and before interpolating the force, we update the halo region with the force from the neighbouring subdomain.
In this work, we define the width of the halo region as a fraction of the thickness of the subdomain, up to one subdomain, since we exchange the halo region only between neighbouring GPUs.
With the same number of GPUs, a pencil subdomain is thicker than a slab subdomain along the axis split by the slab, so the same fraction corresponds to a wider halo region (Figure~\ref{fig:decomposition}).
When a particle travels further than the halo region, the particle is painted at an incorrect position, which biases the density and therefore the force.
At leading order, the displacement of a particle is the Zel'dovich displacement, whose root mean square along one axis is
\begin{equation}
  \sigma_{\rm 1D}^2(z) = \frac{1}{6\pi^2}\int P(k, z)\,{\rm d}k,
  \label{eq:sigma1d}
\end{equation}
with $P(k, z)$ the linear matter power spectrum at wavenumber $k$ and redshift $z$.
The integrand decreases roughly as $k^{-3}$ on small scales, so the displacement of a particle is determined mostly by the linear scales, and the linear power spectrum is sufficient to estimate $\sigma_{\rm 1D}$.
The length $\sigma_{\rm 1D}$ is then independent of the mesh and is $5.9\,{\rm Mpc}/h$ at $z = 0$ for the fiducial cosmology of our calibration of the width of the halo region, and the halo region must therefore exceed a few times $\sigma_{\rm 1D}$, as we verify in Section~\ref{sec:results-halo}.

\paragraph{Integrators.}
To compute the evolved density field with the particle mesh, we must integrate the equations of motion of the particles.
In this work, we implement two integrators.
The first is the FastPM scheme \citep{Feng2016}, in which the particles are evolved by alternating kicks, which update the momentum from the force, and drifts, which update the comoving position from the momentum,
\begin{equation}
  \frac{{\rm d}\bm x}{{\rm d}a} = \frac{\bm v}{a^3 E(a)},
  \qquad
  \frac{{\rm d}\bm v}{{\rm d}a} = \frac{\bm F(\bm x, a)}{a^2 E(a)},
  \label{eq:kickdrift}
\end{equation}
where $\bm x$ is the comoving position, $\bm v$ the conjugate momentum, $\bm F$ the force from the mesh, and $E(a) = H(a)/H_0$ the dimensionless expansion rate.
The FastPM kick and drift factors replace the integrals of these equations over a step by ratios of growth factors, so that a step reproduces the Zel'dovich displacement exactly.
We use this scheme as a kick-drift-kick (KDK) leapfrog, stepped uniformly in the scale factor and started from 2LPT.
The second integrator is BullFrog \citep{Rampf2025}, which steps in the linear growth factor $D_1$, starts from first-order LPT, and recovers the 2LPT trajectory after each completed step.
BullFrog is also used in \textsc{DISCO-DJ}~II \citep{List2025}.
The two integrators evolve different momentum variables,
\begin{equation}
  \bm v = a^3 E(a)\,\frac{{\rm d}\bm x}{{\rm d}a} \quad \text{(KDK leapfrog)},
  \qquad
  \bm\pi = \frac{{\rm d}\bm x}{{\rm d}D_1} \quad \text{(BullFrog)},
  \label{eq:momenta}
\end{equation}
and the drift on the lightcone of Section~\ref{sec:fm-drift} uses the drift of each integrator with its own momentum.
We compare the two integrators and their number of steps in Section~\ref{sec:results-steps}.

\subsection{Observer and lightcone geometry}
\label{sec:fm-lightcone}

\begin{figure}[!htbp]
\centering
\includegraphics[width=\textwidth]{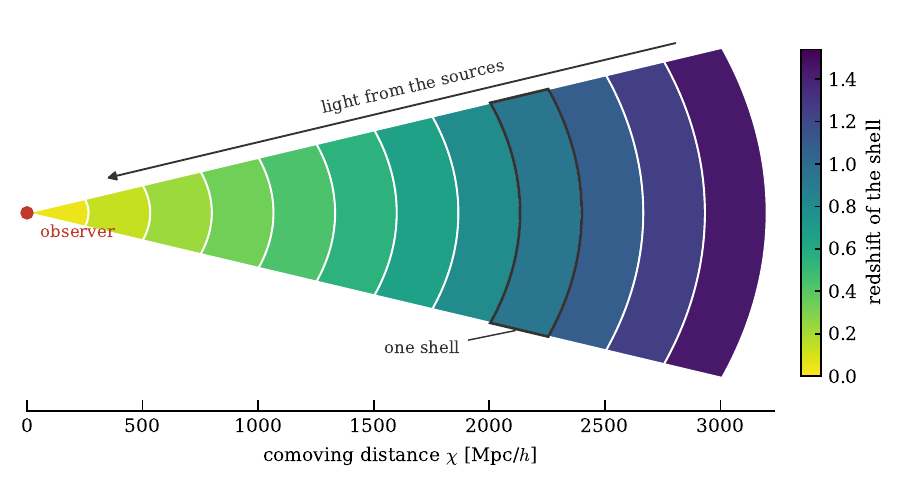}
\caption{\label{fig:lightcone}The past lightcone of an observer (red dot), drawn in comoving distance $\chi$.
The cone is split into concentric shells, each coloured by the redshift of its centre (colour bar), and each shell approximates the matter density at the time at which light crosses that shell.
One shell is outlined, and the arrow along the upper edge follows the light from the sources to the observer.
The shells are uniform in $\chi$ for illustration.
The depth of the DES~Y3 source bins in this geometry is shown in Figure~\ref{fig:depth}.}
\end{figure}

Light emitted by a source at comoving distance $\chi$ reaches the observer today, so the observer sees the matter at distance $\chi$ as it was at the redshift $z(\chi)$.
The observed Universe is therefore the past lightcone of the observer (Figure~\ref{fig:lightcone}).
In the simulation, we build the lightcone from concentric shells around the observer, and each shell approximates the matter density at the time at which light crosses that shell.
To obtain the shear measured from galaxy catalogues, we integrate the matter density along the line of sight through this lightcone, as described in Section~\ref{sec:fm-born}.

\begin{figure}[!htbp]
\centering
\includegraphics[width=\textwidth]{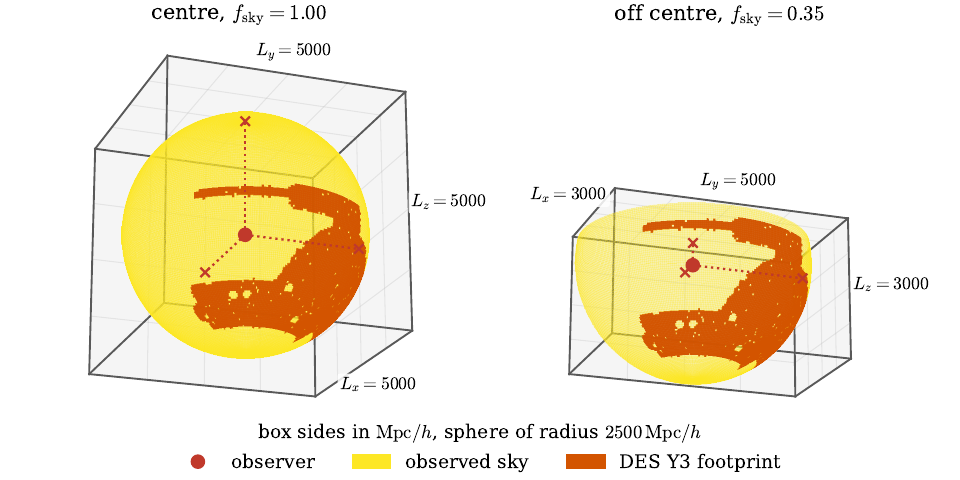}
\caption{\label{fig:observer-views}Position of the observer (red dot) in the box, and the observed sky (yellow) out to a comoving distance of $2500\,{\rm Mpc}/h$, the depth of the first three DES~Y3 source bins.
The two boxes are drawn at the same scale.
On the left, the observer is placed at the centre of a cubic box of side $5000\,{\rm Mpc}/h$ and observes the full sky.
On the right, the observer is placed off centre, at $(0.1, 0.5, 0.9)$ of the cubic box, and the lightcone requires only a box of $3000\times5000\times3000\,{\rm Mpc}/h$, and the observed sky is reduced to a region with $f_{\rm sky} = 0.35$, where $f_{\rm sky}$ is the fraction of the sky covered.
This region still contains the entire DES~Y3 footprint (orange), so a smaller box covers $100\%$ of the survey area.}
\end{figure}

To cover the whole sky, we place the observer at the centre of the box, so that the lightcone stays inside the box in every direction.
The box must then span twice the comoving distance to the furthest source (Figure~\ref{fig:depth}).
The first three DES~Y3 source bins require a $5000\,{\rm Mpc}/h$ box, and the fourth would require $6171\,{\rm Mpc}/h$.
An accurate simulation at that box size would require substantial computational resources, so we exclude the fourth bin from this analysis.
We can also reduce the box size and cover only the survey footprint by placing the observer off the centre, at a position from which the lightcone still covers the footprint (Figure~\ref{fig:observer-views}).

\subsection{Spherical painting}
\label{sec:fm-painting}

To build the lightcone, we project the particles at a snapshot between the two edges of each shell onto a spherical map centred on the observer.
To represent the maps numerically, we use the HEALPix format \citep{Gorski2005}, a tessellation of the sphere into $12 N_{\rm side}^2$ pixels of equal area on rings of constant latitude.
We implement the painting with \textsc{jax-healpy} \citep{Chanial2026}.
With the standard HEALPix binning, the nearest-grid-point (NGP) scheme, each particle is painted onto the pixel that contains it.
The painted map is therefore piecewise constant in the angular position of the particle, so NGP is not differentiable with respect to the particle positions.

\begin{figure}[!htbp]
\centering
\includegraphics[width=\textwidth]{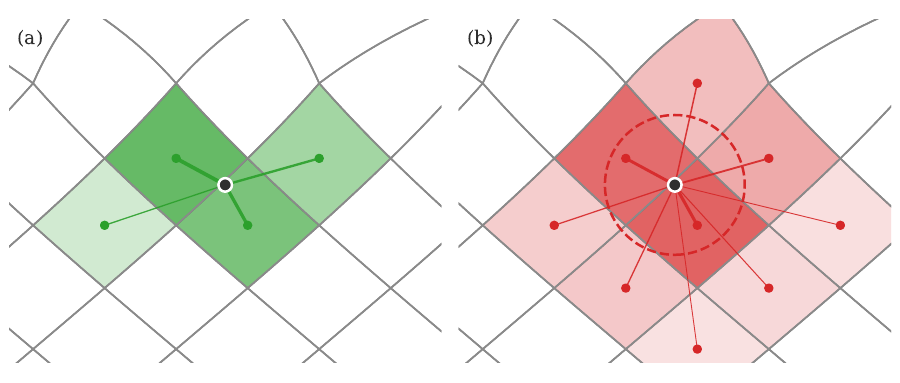}
\caption{\label{fig:stencils}One particle (black dot) painted onto a patch of the $N_{\rm side} = 4$ sphere, drawn in longitude and latitude with the HEALPix pixel outlines in grey.
The fill opacity of a pixel and the width of the line joining its centre to the particle grow with the painting weight of the pixel.
(a) With the bilinear painting, the mass of the particle is spread among the four pixels around it.
(b) With the RBF painting of Equation~\eqref{eq:rbf}, at a full width at half maximum of $1.5$ pixel, the mass of the particle is spread over the pixel under it and its eight neighbours, and the dashed circle has a radius of half the full width.
In both cases the weights sum to one.}
\end{figure}

We implement two differentiable painting schemes instead (Figure~\ref{fig:stencils}).
In the bilinear painting, the mass of each particle is spread among the four pixels around it with the bilinear interpolation weights of HEALPix, which we reimplement in \textsc{JAX} following the same rules as \texttt{get\_interp\_weights} of \textsc{healpy} \citep{Zonca2019}.
The bilinear painting is differentiable with respect to the particle positions, and its smoothing is determined by the pixel geometry.
In the second scheme, the mass of each particle is spread on a stencil of nine pixels, the central pixel and its eight neighbours, obtained through a \textsc{JAX} reimplementation of \texttt{get\_all\_neighbours}, with a Gaussian radial basis function (RBF) of the great-circle separation $\vartheta_j$ between the direction $\hat{\bm n}_p$ of the particle and the centre $\hat{\bm n}_j$ of pixel $j$,
\begin{equation}
  \vartheta_j = \arccos\bigl(\hat{\bm n}_p \cdot \hat{\bm n}_j\bigr),
  \qquad
  \tilde w_j = \frac{\exp\bigl(-\vartheta_j^2 / 2\sigma^2\bigr)}{\sum_k \exp\bigl(-\vartheta_k^2 / 2\sigma^2\bigr)},
  \label{eq:rbf}
\end{equation}
where $\tilde w_j$ is the weight of pixel $j$, $\sigma$ the standard deviation of the Gaussian in radians, and the sum over $k$ runs over the stencil.
With these normalised weights, the mass of each particle is conserved.
We define the kernel width as a full width at half maximum in pixels.
The width is a tuning parameter of the RBF painting.
The bilinear weights interpolate in longitude along the two rings around the particle and then in latitude \citep{Zonca2019}, so the bilinear stencil follows the ring geometry of HEALPix, whereas the RBF weights depend only on the angular distance to the pixel centres.
Another advantage of the RBF painting scheme is that it has a tunable width parameter that 
 allows us to control the smoothing, in order to reduce the damping of small scales caused by the spreading of the mass of each particle.
We explore this tuning in Section~\ref{sec:results-painting}.
Finally, the painted mass of each shell is divided by the volume of its pixels to obtain the density $\rho_j$, and the overdensity of shell  $j$ is $\delta_j(\hat{\bm n}) = \rho_j(\hat{\bm n})/\bar\rho_j - 1$, with $\bar\rho_j$ the mean density of the shell.

\subsection{Shell spacing}
\label{sec:fm-spacing}

To construct the lightcone, we stop the simulation at specific redshifts, where we take snapshots of the particles and paint them onto spherical maps as described in Section~\ref{sec:fm-painting}.
Each snapshot is assigned the redshift of the centre of its shell.
The lightcone is therefore defined by the number of shells and by the placement of their edges, which we call the shell spacing and which can follow several laws in distance or in time, as we discuss below.
The shell spacing and the number of shells are two design parameters that must be tuned for each simulation, because together they determine the width of each shell, which presents a trade-off.
On one hand, a thin shell contains few particles, so shot noise dominates the painted density of the shell.
On the other hand, since we set the redshift of every particle to that of the shell centre, for a wide shell this approximation can produce incorrect density shells.

\begin{figure}[!htbp]
\centering
\includegraphics[width=\textwidth]{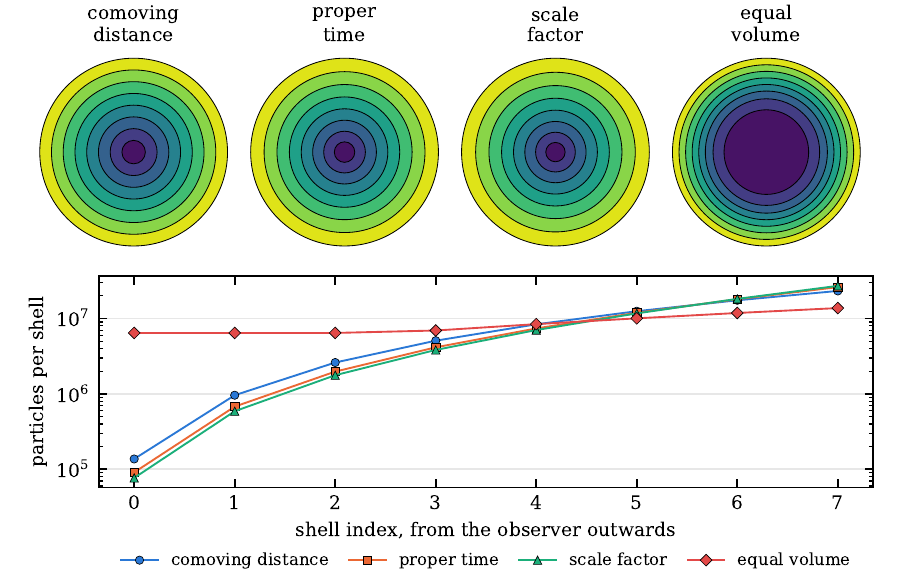}
\caption{\label{fig:spacing-laws}Four shell spacing laws, shown on an illustrative lightcone of eight shells out to $1000\,{\rm Mpc}/h$, in a $2000\,{\rm Mpc}/h$ box at $512^3$ with the observer at the centre.
Top row: the shells drawn to scale, coloured by their index from the observer outwards, for edges uniform in comoving distance, in proper time, and in scale factor, and for equal-volume edges with the outermost shells limited to a minimum width of $70\,{\rm Mpc}/h$.
Bottom: the mean number of particles in each shell.
With the three uniform laws, the innermost shell contains about $200$ times fewer particles than the outermost one, and with equal volume, the particle count stays nearly flat across the lightcone.}
\end{figure}

There are several ways to define the shell spacing of a lightcone simulation.
The edges can be placed uniformly in comoving distance \citep{Takahashi2017, Liu2018}, in proper time \citep{Kacprzak2023, Jeffrey2024}, or in scale factor \citep{Bayer2025, MenaFernandez2026}.
With uniform proper time or uniform scale factor, the innermost shell is the thinnest and the shells widen outwards, and with uniform comoving distance all shells have the same width.
In all three laws, the volume of a shell grows with the square of its distance from the observer, so by geometry alone the innermost shell contains orders of magnitude fewer particles than the outermost one (Figure~\ref{fig:spacing-laws}).
We therefore introduce an equal-volume spacing, with a mechanism that controls how wide the innermost shell and how thin the outermost shell can be.
The four laws place the shell edges in comoving distance from the observer, and therefore apply to any position of the observer in the box.

In the equal-volume spacing, we place the edges at
\begin{equation}
  \chi_i = \chi_{\max}\left(\frac{i}{N_{\rm s}}\right)^{1/3},
  \label{eq:equal-volume}
\end{equation}
where $\chi_{\max}$ is the outer radius of the lightcone, $N_{\rm s}$ the number of shells, and $i$ the index of the edge counted from the observer.
Every shell then has the same volume and contains the same mean number of particles, the innermost shell included (Figure~\ref{fig:spacing-laws}).
The width of a shell decreases outwards as $\chi^{-2}$, so the outermost shells can become thinner than the displacement of a particle in one time step, while the innermost shell becomes a ball of radius $\chi_{\max}\,N_{\rm s}^{-1/3}$.
We therefore choose a minimum width $\Delta\chi_{\min}$ and widen every shell that would be thinner than $\Delta\chi_{\min}$ under the equal-volume law to this width.
For the other shells, we apply the equal-volume law over the remaining radius.
With a larger $\Delta\chi_{\min}$, the equal-volume shells cover a smaller radius, so the innermost shell becomes thinner.
Thus, the $\Delta\chi_{\min}$ parameter controls the width of both the innermost and the outermost shells.
In Figure~\ref{fig:spacing-laws}, with $\Delta\chi_{\min} = 70\,{\rm Mpc}/h$, the innermost shell is $451\,{\rm Mpc}/h$ wide instead of $500\,{\rm Mpc}/h$.
We compare the equal-volume spacing with uniform spacing in scale factor in Section~\ref{sec:results-spacing}.

\subsection{Drift on the lightcone}
\label{sec:fm-drift}

In the equal-volume spacing of Section~\ref{sec:fm-spacing}, the innermost shell is the widest of the lightcone, regardless of the value of $\Delta\chi_{\min}$.
More generally, the approximation of a single redshift per shell fails if the shell is sufficiently wide, since the particles near the edges cross the lightcone at redshifts far from that of the shell centre.
To reduce this error, we apply a drift on the lightcone before painting onto spherical maps, in which every particle is drifted from the snapshot to the scale factor at which it crosses the lightcone.

\begin{figure}[!htbp]
\centering
\includegraphics[width=\textwidth]{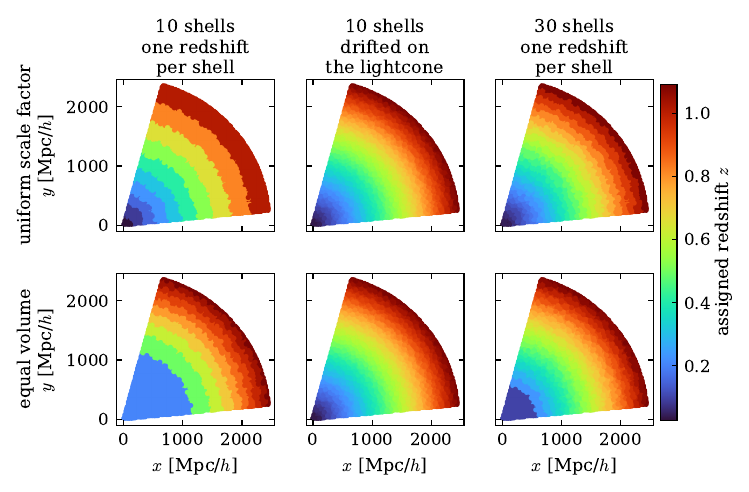}
\caption{\label{fig:redshift}The redshift assigned to each particle when the lightcone is painted, drawn on a wedge of one particle cloud in the plane of the box, with the observer at the origin, so that the radius is the comoving distance and the colour the assigned redshift.
The rows are uniform scale-factor spacing (top) and equal-volume spacing (bottom), each with the shell edges of its own run.
The columns show ten shells with one redshift per shell, the same ten shells with the drift on the lightcone, and $30$ shells with one redshift per shell.
In the drifted column, each particle is coloured by the redshift of its own comoving distance, which is the redshift assigned by the drift.
The illustration is a $256^3$ run in the $5000\,{\rm Mpc}/h$ box, painted over $[80, 2450]\,{\rm Mpc}/h$.
With ten equal-volume shells, every particle out to $1160\,{\rm Mpc}/h$ has the same redshift, whereas the bands of the uniform scale-factor spacing are $165$ to $358\,{\rm Mpc}/h$ wide.
The drifted column is the same in both rows, because the drifted assignment depends on the geometry alone, and with $30$ shells the assignment with one redshift per shell approaches it.}
\end{figure}

\begin{figure}[!htbp]
\centering
\includegraphics[width=0.7\textwidth]{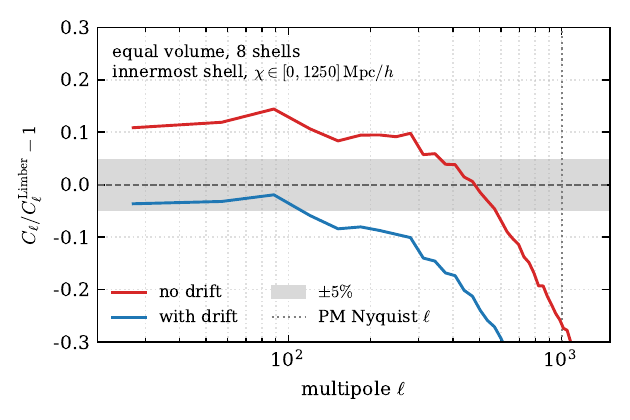}
\caption{\label{fig:drift-spectrum}Angular power spectrum of the innermost shell of an eight-shell equal-volume lightcone, $\chi \in [0, 1250]\,{\rm Mpc}/h$, over its Limber number-count prediction, minus one, with one redshift per shell (red) and with the drift on the lightcone (blue).
The simulation is a $2560^3$ particle mesh in the $5000\,{\rm Mpc}/h$ box, with $50$ BullFrog steps, and the shells are painted at $N_{\rm side} = 2048$ with NGP.
The prediction uses the halofit power spectrum and the pixel window of $N_{\rm side} = 2048$, and the spectra are binned in linear bandpowers of $32$ multipoles.
The grey band marks $\pm 5\%$, and the dotted line the PM Nyquist multipole $\pi\chi/\Delta x$ at the centre of the shell.
For $\ell \leq 100$, the shell is $11$ to $14\%$ above the prediction with one redshift per shell, and within $4\%$ of the prediction with the drift applied.}
\end{figure}

To apply the drift on the lightcone, we compute the comoving distance $\chi_p$ between each particle and the observer at the snapshot, and invert the distance--redshift relation to obtain the crossing scale factor $a_{\rm c} = a(\chi_p)$.
We then drift the particle from the snapshot scale factor $a_{\rm s}$ to $a_{\rm c}$ with the drift operator of the integrator,
\begin{equation}
  \bm x(a_{\rm c}) = \bm x(a_{\rm s}) + f(a_{\rm s}, a_{\rm c})\,\bm p,
  \label{eq:lightcone-drift}
\end{equation}
where $\bm p$ is the momentum of Equation~\eqref{eq:momenta}, $\bm v$ for the KDK leapfrog and $\bm\pi$ for BullFrog.
For BullFrog, the drift factor $f$ is the difference of growth factors $D_1(a_{\rm c}) - D_1(a_{\rm s})$, and for the KDK leapfrog, $f$ is the FastPM drift factor over the same interval.
Since we use the drift of the integrator itself, the drift on the lightcone does not produce an additional approximation beyond that of the integrator.
Figure~\ref{fig:redshift} shows the redshift of each particle in one simulation, with one redshift per shell and with the drift on the lightcone.
With one redshift per shell, the redshift changes in steps at the shell edges, and with ten equal-volume shells every particle out to $1160\,{\rm Mpc}/h$ has the same redshift.
With the drift, the redshift of each particle depends on its comoving distance alone and is identical for both spacings.
Figure~\ref{fig:drift-spectrum} shows the impact of the drift on the angular power spectrum of the innermost shell of an eight-shell equal-volume simulation.
For $\ell \leq 100$, this shell is $11$ to $14\%$ above the Limber prediction with one redshift per shell, and within $4\%$ of the prediction with the drift applied.

The drift on the lightcone was introduced in \textsc{MADLens} \citep{Boehm2021}, for a projection on the flat sky from an observer fixed at the centre of one face of the box.
We generalise this drift operator to work on the curved sky with HEALPix maps, and make the position of the observer a parameter of the simulation, so that the observer can be placed off centre to cover only the survey footprint, as mentioned in Section~\ref{sec:fm-lightcone}.

\subsection{Lensing maps}
\label{sec:fm-born}

Once we have built the lightcone, we obtain the convergence maps $\kappa$ by integrating the overdensity of the shells along the line of sight using the Born approximation, which evaluates the density along undeflected light rays.
Each shell then contributes to the convergence in proportion to its lensing weight.
For a source plane at comoving distance $\chi_s$,
\begin{equation}
  \begin{split}
    \kappa(\hat{\bm n}; \chi_s) &= \frac{3}{2}\,\Omega_m \left(\frac{H_0}{c}\right)^2 \sum_j W_j(\chi_s)\,\delta_j(\hat{\bm n}), \\
    W_j(\chi_s) &= \int_{{\rm shell}\ j} {\rm d}\chi\;\chi\,\bigl(1 + z(\chi)\bigr)\left(1 - \frac{\chi}{\chi_s}\right),
  \end{split}
  \label{eq:born}
\end{equation}
where $\hat{\bm n}$ is the line of sight, $\delta_j$ the overdensity of shell $j$ painted in Section~\ref{sec:fm-painting}, and $W_j$ the lensing weight of shell $j$, integrated over the part of the shell in front of the source.
For sources at $z_s = 1$, post-Born corrections to the convergence power spectrum are negligible down to sub-arcminute scales \citep{Petri2017, Ferlito2024}, which are smaller than the scales that our gravity solver can resolve correctly.
We therefore adopt the Born approximation in this work.

To obtain the convergence of each of the tomographic bins of Figure~\ref{fig:depth}, we integrate over redshift the contribution of each shell, weighted by the fraction of source galaxies of the bin at that redshift,
\begin{equation}
  \kappa_i(\hat{\bm n}) = \int {\rm d}z\; n_i(z)\,\kappa\bigl(\hat{\bm n}; \chi_s(z)\bigr),
  \label{eq:born-nz}
\end{equation}
where $i$ is the index of the bin, $n_i(z)$ the normalised redshift distribution of the source galaxies of bin $i$, $\kappa$ the convergence of Equation~\eqref{eq:born}, and $\chi_s(z)$ the comoving distance to redshift $z$.
We thus obtain one convergence map per tomographic bin.

From the convergence map of each tomographic bin, we obtain the shear map through the curved-sky Kaiser--Squires relation \citep{Kaiser1993, Wallis2022}, which relates the spherical harmonic coefficients of the convergence and of the $E$-mode shear,
\begin{equation}
  \gamma^E_{\ell m} = \sqrt{\frac{(\ell+2)(\ell-1)}{\ell(\ell+1)}}\;\kappa_{\ell m},
  \label{eq:ks}
\end{equation}
where $\ell$ is the multipole and $m$ its order.
Since our simulations contain no systematics, we set the $B$-mode coefficients to zero, as done in \textsc{BornRaytrace} \citep{Jeffrey2021}.
We compute the spherical harmonic transforms with \textsc{s2fft} \citep{Price2024} through \textsc{jax-healpy} \citep{Chanial2026}.

\section{Gradients through the distributed lightcone}
\label{sec:grad}

Explicit field-level inference relies on gradient-based samplers and optimisers \citep{Porqueres2022, Bayer2023, Zhou2024, SimonOnfroy2025, Omori2026}, which require the gradient of the log-posterior of Equation~\eqref{eq:posterior} with respect to every latent variable.
The latent field has one variable per mesh cell, which amounts to $10^9$ or more variables for the meshes of Section~\ref{sec:results}.
Reverse-mode automatic differentiation in \textsc{JAX} \citep{Baydin2018, Bradbury2018} computes this gradient as a vector--Jacobian product, at the cost of a few forward evaluations regardless of the number of latent variables, so the whole simulation can be differentiated without writing its adjoint analytically.
However, reverse mode stores every intermediate state of the time integration.
For a $4096^3$ mesh in double precision, the positions and momenta of one state already occupy about $3.3$\,TB.
When differentiating a simulation, we store one such state per step, so the memory usage is heavy even for high-performance computing clusters.
Differentiating the time integration therefore requires a dedicated adjoint algorithm, as identified \citep{LSSTDESC2026} and addressed \citep{Li2024, List2025} in previous work, and we extend these algorithms to a distributed simulation painted onto spherical lightcone shells.
We describe the two adjoint algorithms of this work in Sections~\ref{sec:grad-reverse} and~\ref{sec:grad-checkpoint}.

\subsection{Reverse adjoint}
\label{sec:grad-reverse}

In the reverse adjoint, as implemented in \textsc{pmwd} \citep{Li2024} and \textsc{DISCO-DJ}~II \citep{List2025}, the memory is constant in the number of steps, because the particles are integrated backwards instead of being stored.
We extend this implementation from a single GPU to a distributed simulation, and from particle observables to painted spherical lightcone shells.
We keep only the painted shells and the final state in the forward pass.
In the backward pass, we start from the final state, reconstruct each earlier state by inverting the integrator step that produced it, and add the cotangent of each shell to the running adjoint at the snapshot of that shell, from the innermost shell outwards (Algorithm~\ref{alg:adjoint}, Appendix~\ref{app:adjoint}).
Each backward step requires two force evaluations, once to invert the step and once to linearise it, which means that differentiating the simulation with the reverse adjoint costs about three times as many force evaluations as the forward pass.

\subsection{Checkpointed adjoint}
\label{sec:grad-checkpoint}

\begin{figure}[!htbp]
\centering
\includegraphics[width=0.9\textwidth]{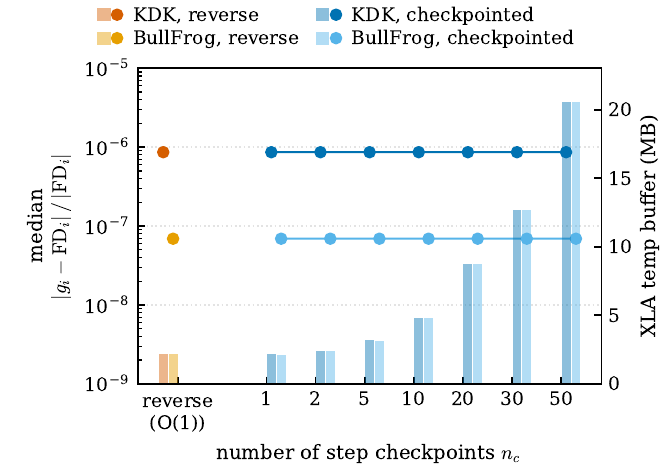}
\caption{\label{fig:adjoint-memory}Memory and accuracy of the gradient against the number of step checkpoints, on a $16^3$ mesh with $50$ integration steps.
The bars show the temporary memory reported by XLA, in megabytes (right-hand axis), and the markers the median relative error $|g_i - \mathrm{FD}_i|/|\mathrm{FD}_i|$ between the gradient $g_i$ with respect to voxel $i$ and the central finite difference $\mathrm{FD}_i$, over the $16$ voxels with the largest gradient (left-hand axis).
With the reverse adjoint (orange), no checkpoint is stored and the memory is $2.2$\,MB.
With the checkpointed adjoint (blue), the memory grows from just over $2$\,MB at one checkpoint to about $20.5$\,MB at $50$.
KDK is shown in the darker shade of each pair and BullFrog in the lighter.
The error is the same at every checkpoint count.}
\end{figure}

In the checkpointed adjoint, we use the recursive checkpointing of \textsc{Equinox} \citep{Kidger2021}, which implements online checkpointing \citep{Stumm2010, Wang2009}.
Online checkpointing places the checkpoints as the forward pass advances, and therefore applies to an integration with an arbitrary number of steps.
In the forward pass, we store $n_c$ step checkpoints, each holding the state of the integration at one step, and in the backward pass, we recompute the steps between two step checkpoints from the nearest one.
The memory of the gradient therefore grows with $n_c$, while the gradient itself is the same at every checkpoint count (Figure~\ref{fig:adjoint-memory}).
On a $16^3$ mesh with $50$ steps, the working memory grows tenfold from one checkpoint to $50$.
The checkpointed adjoint thus trades memory for computation time.
Previous differentiable particle-mesh codes rejected checkpointing because its high memory cost makes it prohibitive on a single GPU \citep{Li2024, List2025}.
In a distributed simulation, the checkpoints are split across the GPUs, and we show in Section~\ref{sec:perf-gradient} that the checkpointed adjoint then fits in memory and computes the gradient several times faster than the reverse adjoint.

\paragraph{Distribution and validation.}
Both adjoints are built from the same distributed operators as the forward model, the FFTs and halo exchanges of Section~\ref{sec:fm-pm}, which makes the adjoints themselves distributed.
We validated both adjoints against central finite differences in double precision, and the two agree with each other to about $10^{-11}$ relative.

\section{Performance}
\label{sec:perf}

We ran every benchmark on the NVIDIA H100 GPUs of the Jean~Zay supercomputer, with $80$\,GB of memory each.
We split the fields of the simulation over a two-dimensional grid of GPUs, in which both axes split the particles and the three-dimensional density, the first axis splits the pixels of the shells and of the convergence maps, and the second splits the tomographic bins.
Every field, whether particles, three-dimensional, or spherical, is therefore distributed and never stored entirely on a single GPU.
For the scaling tests of this section, we use a slab decomposition, in which the grid of GPUs has a single axis along one dimension of the mesh.

\subsection{Forward pass}
\label{sec:perf-forward}

At the configuration calibrated in Section~\ref{sec:results}, a $2560^3$ lightcone in the $5000\,{\rm Mpc}/h$ box with $30$ BullFrog steps in double precision takes $28.3$\,s per evaluation on $128$ GPUs.
The largest mesh we evaluated, $4096^3$ with $50$ BullFrog steps, takes $78.6$\,s on $512$ GPUs.
The Born integration of $20$ shells into three tomographic bins at $N_{\rm side} = 2048$ takes under $20$\,ms on $16$ GPUs, so the gravity solver dominates the cost of the simulation.

\begin{figure}[!htbp]
\centering
\begin{subfigure}{0.49\textwidth}
  \includegraphics[width=\textwidth]{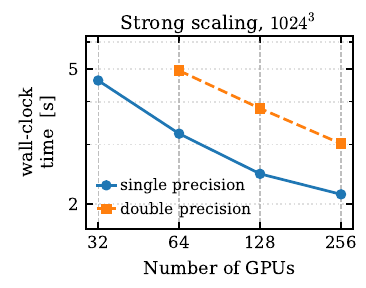}
  \caption{Strong scaling, wall-clock time.}
\end{subfigure}\hfill
\begin{subfigure}{0.49\textwidth}
  \includegraphics[width=\textwidth]{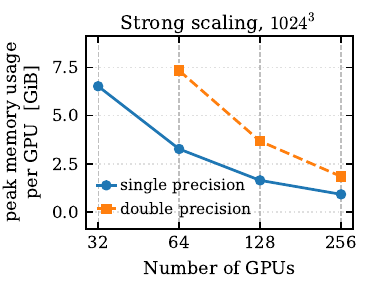}
  \caption{Strong scaling, memory usage per GPU.}
\end{subfigure}

\vspace{0.6em}
\begin{subfigure}{0.49\textwidth}
  \includegraphics[width=\textwidth]{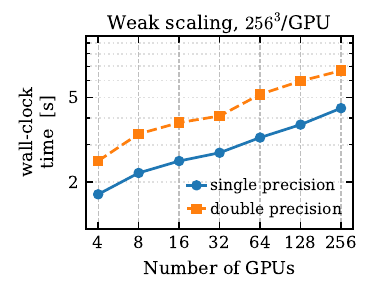}
  \caption{Weak scaling, wall-clock time.}
\end{subfigure}\hfill
\begin{subfigure}{0.49\textwidth}
  \includegraphics[width=\textwidth]{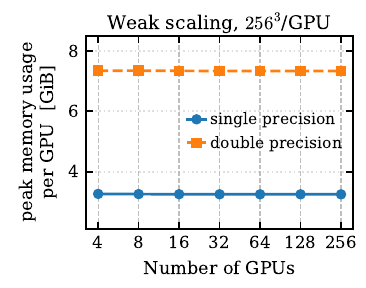}
  \caption{Weak scaling, memory usage per GPU.}
\end{subfigure}
\caption{\label{fig:scaling}Scaling of the forward pass, the distributed particle mesh with its lightcone painting, with $50$ BullFrog steps, $20$ shells, and a $5000\,{\rm Mpc}/h$ box under a slab decomposition.
The upper panels show strong scaling, at a fixed mesh resolution of $1024^3$, and the lower panels weak scaling, with $256^3$ cells per GPU.
The left panels give the wall-clock time and the right panels the peak memory usage per GPU, against the number of GPUs, in single precision (blue) and double precision (orange).
Under strong scaling, the time and the memory usage per GPU decrease as GPUs are added, and under weak scaling, the memory usage per GPU stays constant as the mesh grows.
The forward pass therefore scales in performance and in memory usage, and any mesh resolution is attainable with a sufficient number of GPUs.}
\end{figure}

We measure the strong scaling, in which the mesh resolution is fixed and GPUs are added, and the weak scaling, in which the mesh grows with the number of GPUs at a fixed volume per GPU (Figure~\ref{fig:scaling}).
Since every field is split over the GPUs, the memory usage per GPU decreases as more GPUs are added under strong scaling and stays constant under weak scaling, which means that each GPU we add raises the total memory of the simulation and allows a higher mesh resolution.
Under strong scaling, the time of the forward pass also decreases with the number of GPUs.
We conclude that the forward pass scales well as we add more GPUs.

\subsection{Backward pass}
\label{sec:perf-gradient}

\begin{figure}[!htbp]
\centering
\includegraphics[width=\textwidth]{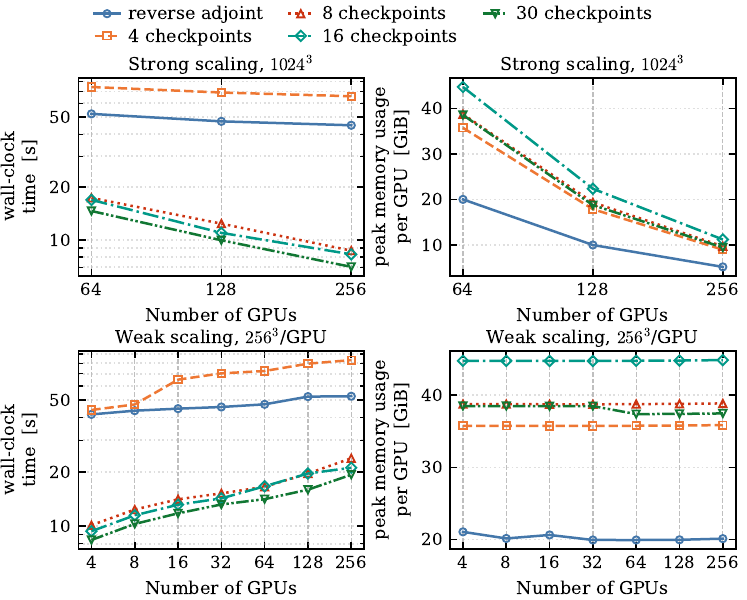}
\caption{\label{fig:scaling-gradient}Scaling of the backward pass, which computes the gradient with respect to the initial conditions, in the box and decomposition of Figure~\ref{fig:scaling}, in double precision with $30$ steps and $20$ shells.
The upper row shows strong scaling, at a fixed mesh resolution of $1024^3$, and the lower row weak scaling, with $256^3$ cells per GPU, with the wall-clock time on the left and the peak memory usage per GPU on the right.
The curves show the reverse adjoint and the checkpointed adjoint with $4$, $8$, $16$, and $30$ checkpoints, distinguished by colour, line style, and marker.
Just like the forward pass, the time and the memory usage per GPU decrease as GPUs are added under strong scaling, and the memory usage per GPU stays constant under weak scaling.
The backward pass thus reaches any mesh resolution with a sufficient number of GPUs, and the checkpointed adjoint with $30$ checkpoints is the fastest.}
\end{figure}

We measure the performance of the backward pass, which computes the gradient with respect to the initial conditions, under the same strong and weak scaling, for the reverse adjoint and for the checkpointed adjoint with $4$, $8$, $16$, and $30$ checkpoints over the $20$ shells (Figure~\ref{fig:scaling-gradient}).
As in the tests of the forward pass, the memory usage per GPU of the backward pass decreases as more GPUs are added under strong scaling and stays constant under weak scaling.
We conclude that the backward pass also scales well as we add more GPUs.

Under weak scaling, the checkpointed adjoint with $30$ checkpoints requires $37.5$\,GiB per GPU on $256$ GPUs for $4.3 \times 10^9$ parameters, well within the $80$\,GB of an NVIDIA H100 GPU.
Distributing the simulation thus makes checkpointing affordable in memory, unlike the single-GPU codes of previous work \citep{Li2024, List2025}.
Adding more checkpoints also makes the adjoint faster, and with $30$ checkpoints the gradient is several times faster than with the reverse adjoint.
With $8$ or $16$ checkpoints, fewer than the shells of the lightcone, the shells are recomputed in the backward pass, and the buffers of this recomputation need more memory than the extra stored states.
We therefore use the checkpointed adjoint in this work, with a number of checkpoints $n_c$ at least equal to the number of shells $N_{\rm s}$, so that the backward pass makes use of the stored shells.
The reverse adjoint, for which the states of the integration are not stored, remains the better choice when memory is limited.

\section{Calibrating the simulation for Stage IV surveys}
\label{sec:results}

Explicit field-level inference requires an accurate simulation.
In this section, we calibrate the design choices of Section~\ref{sec:fm} and determine down to which scales a fast differentiable simulation matches CosmoGridV1 \citep{Kacprzak2023}, a suite of simulations used in the analysis of real DES~Y3 data \citep{Jeffrey2024}.
We chose DES~Y3 \citep{Amon2022, Secco2022} because it is a precursor of LSST \citep{Ivezic2019}.
Table~\ref{tab:runs} lists the configuration of every simulation of this section.

\begin{table}[!htbp]
\centering
\small
\setlength{\tabcolsep}{4pt}
\begin{tabular}{lllllll}
\toprule
Simulation & Box [Mpc/$h$] & Mesh & Shells & Solver, steps & GPUs & Section \\
\midrule
Step count & $2000$ & $2048^3$ & $10$ & both, $10$--$50$ & $64$ & \ref{sec:results-steps} \\
Halo region & $2000$ & $512^3$--$3072^3$ & $10$ & BullFrog, $50$ & $4$--$256$ & \ref{sec:results-halo} \\
Painting & $2000$ & $2048^3$ & $10$ & BullFrog, $50$ & $64$ & \ref{sec:results-painting} \\
Shell spacing & $5000$ & $4096^3$ & $20$ & BullFrog, $100$ & $512$ & \ref{sec:results-spacing} \\
CosmoGrid comparison & $5000$ & $512^3$--$4096^3$ & $20$ & BullFrog, $100$ & $4$--$512$ & \ref{sec:results-kappa} \\
\bottomrule
\end{tabular}
\caption{\label{tab:runs}Configuration of the calibration simulations.
The box is the comoving side of the cubic simulation volume, the mesh is both the grid resolution and the number of particles, and ``both'' marks a simulation repeated with KDK and BullFrog.
The shells are painted at $N_{\rm side} = 2048$, except in the simulations of the halo region ($N_{\rm side} = 512$), and every simulation is in double precision.}
\end{table}

\subsection{Integrator and step count}
\label{sec:results-steps}

\begin{figure}[!htbp]
\centering
\includegraphics[width=\textwidth]{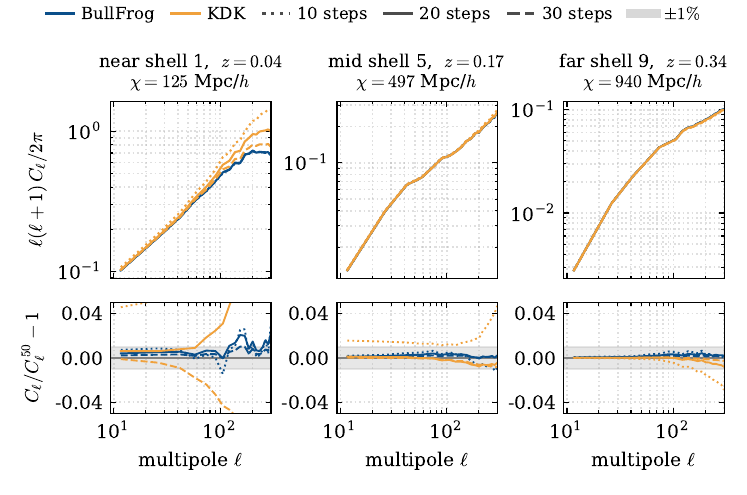}
\caption{\label{fig:steps}Angular power spectrum of a near, a mid, and a far shell of a ten-shell lightcone up to $\ell = 300$, simulated with BullFrog and KDK at $10$, $20$, and $30$ steps.
The upper panels show the band power $\ell(\ell+1)C_\ell/2\pi$ of the shell overdensity, and the lower panels the ratio to the $50$-step simulation of the same integrator, minus one, with a grey band at $\pm1\%$.
BullFrog converges with every step added on every shell, and the nearest shell is the most sensitive to the step count.
KDK has not converged on the nearest shell at $30$ steps.}
\end{figure}

Section~\ref{sec:fm-pm} introduced two integrators, the KDK leapfrog of FastPM and BullFrog.
For the three-dimensional matter power spectrum, BullFrog reaches a given accuracy with fewer steps than FastPM \citep[][Figure~8]{Rampf2025}.
We test whether the same holds on the lightcone, where each shell is painted from the state of the simulation at its own scale factor.
Both integrators start from the same initial conditions and evolve with $10$, $20$, and $30$ steps, and we compare each simulation with the $50$-step simulation of the same integrator (Figure~\ref{fig:steps}).

With BullFrog, the difference with the $50$-step simulation decreases with every step added.
At $30$ steps and up to $\ell = 300$, the nearest shell, the most sensitive to the step count, is within $1\%$, and the farther shells are within $0.2\%$.
KDK has not converged even at $50$ steps, as expected from the lower order of its steps (Section~\ref{sec:fm-pm}).
On the tomographic convergence maps obtained by integrating the density shells along the line of sight (Section~\ref{sec:fm-born}), the power of the KDK leapfrog exceeds the power of the $50$-step BullFrog simulation by $21\%$ at $30$ steps and by $8\%$ at $50$ steps, in the $5000\,{\rm Mpc}/h$ box at $2560^3$ with $20$ equal-volume shells.
In the same simulations, the power of BullFrog changes by at most $1\%$ between $20$ and $50$ steps.
BullFrog therefore converges at $30$ steps.

\subsection{Halo region}
\label{sec:results-halo}

\begin{figure}[!htbp]
\centering
\includegraphics[width=\textwidth]{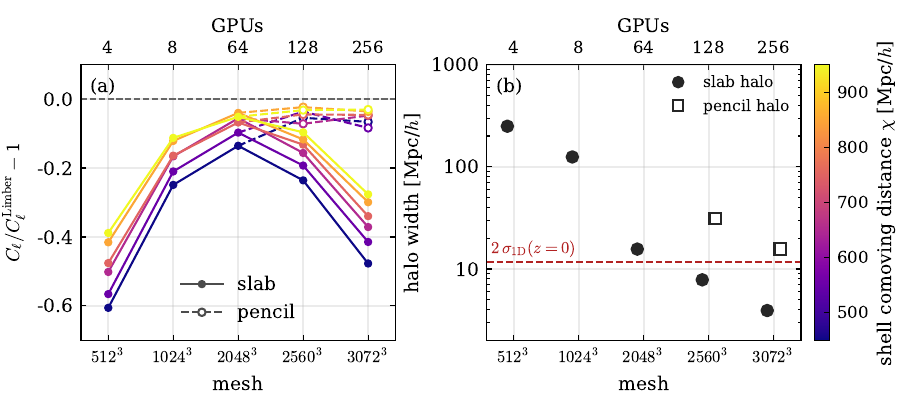}
\caption{\label{fig:halo}Power of the density shells and width of the halo region against the mesh, for the $2000\,{\rm Mpc}/h$ box with ten shells painted at $N_{\rm side} = 512$, under slab and pencil decompositions, with the number of GPUs on the upper axis.
(a) Ratio of the $(2\ell+1)$-weighted sums of the measured angular power of each shell beyond $400\,{\rm Mpc}/h$ and of the Limber prediction for its number counts, including the pixel window of $N_{\rm side} = 512$, over $\ell \in [270, 330]$, minus one.
(b) Width of the halo region, half a subdomain along each split axis, against the threshold of $2\,\sigma_{\rm 1D}$ at $z = 0$, with $\sigma_{\rm 1D}$ from Equation~\eqref{eq:sigma1d}.
At $2560^3$ and $3072^3$ the slab halo region is below the threshold and every shell loses power, whereas the pencil halo region exceeds the threshold.
The halo region must be tuned to the decomposition to avoid artefacts on the large scales of the simulation.}
\end{figure}

In Section~\ref{sec:fm-pm}, we explained that a particle travelling further than the halo region is painted at an incorrect position, and that the halo region must exceed a few times $\sigma_{\rm 1D}$ of Equation~\eqref{eq:sigma1d}.
We measure the width of the halo region required to keep the density shells unbiased by simulating the $2000\,{\rm Mpc}/h$ box at meshes from $512^3$ to $3072^3$, with the halo region at half a subdomain (Figure~\ref{fig:halo}).
A mesh with a higher resolution requires more GPUs to fit in memory, so under a slab decomposition the halo region narrows as the mesh grows, from $250\,{\rm Mpc}/h$ at $512^3$ on $4$ GPUs to $15.6\,{\rm Mpc}/h$ at $2048^3$ on $64$ GPUs, $7.8\,{\rm Mpc}/h$ at $2560^3$ on $128$ GPUs, and $3.9\,{\rm Mpc}/h$ at $3072^3$ on $256$ GPUs, or $2.6$, $1.3$, and $0.7\,\sigma_{\rm 1D}$ for the last three meshes.
We evaluate $\sigma_{\rm 1D}$ at $z = 0$, at the end of the simulation, when the displacements of the particles are largest.
At $\ell \approx 300$, the power of the shells beyond $400\,{\rm Mpc}/h$ lies below the Limber prediction, with the largest deficit for the nearest shell and the smallest for the farthest, from $14$ to $5\%$ at $2048^3$, due to the insufficient resolution of the mesh, and from $24$ to $10\%$ at $2560^3$ and from $48$ to $28\%$ at $3072^3$, due to the insufficient width of the halo region.
To separate the effect of the halo region from the effect of the mesh, we rerun the $2560^3$ and $3072^3$ simulations on the same numbers of GPUs with a pencil decomposition, on grids of $32 \times 4$ and $64 \times 4$ GPUs, for which the width of the halo region along the thinner dimension of the subdomain is $31.2$ and $15.6\,{\rm Mpc}/h$, or $5.3$ and $2.6\,\sigma_{\rm 1D}$, for $2560^3$ and $3072^3$ respectively.
With the pencil decomposition, the largest deficit is $7\%$ at $2560^3$ and $8\%$ at $3072^3$, against $24$ and $48\%$ with the slab decomposition.
The loss of power of the slab simulations is therefore due to an insufficient width of the halo region, since a halo region of $1.3\,\sigma_{\rm 1D}$ causes a loss of power at large scales, whereas a halo region of $2.6\,\sigma_{\rm 1D}$ is sufficient, and we adopt $2\,\sigma_{\rm 1D}$ as the threshold.

A wider halo region costs more memory, because each subdomain is padded on both sides along every split axis.
For a given number of GPUs and the same width of the halo region, slabs and pencils have similar memory usage.\footnote{A slab pads the full $N \times N$ cross-section of the mesh on each side, and a pencil pads two narrower faces on each side. For a mesh of $N^3$ cells and a halo of $h$ cells, a slab pads $2hN^2$ cells per GPU, and a $p_x \times p_y$ pencil pads $2hN^2(1/p_x + 1/p_y) + 4h^2N$. For $p_x, p_y \geq 2$, the pencil padding is therefore at most that of the slab plus the $4h^2N$ corner cells.}
The pencil FFT requires two transpositions between GPUs and the slab FFT only one, so slabs are faster.
We therefore use a slab decomposition and widen its halo region to clear $2\,\sigma_{\rm 1D}$, up to the limit of one subdomain.
When the halo region required to clear $2\,\sigma_{\rm 1D}$ exceeds one subdomain, we switch to a pencil decomposition.

\subsection{Spherical painting}
\label{sec:results-painting}

\begin{figure}[!htbp]
\centering
\includegraphics[width=0.85\textwidth]{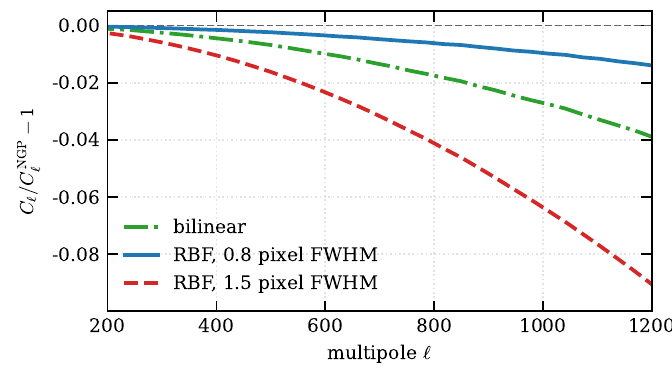}
\caption{\label{fig:painting}Ratio of the angular power spectrum to that of NGP, minus one, for one shell ($\chi \approx 822\,{\rm Mpc}/h$, $z = 0.295$) of the $2048^3$ simulation, painted at $N_{\rm side} = 2048$ with the bilinear painting and with the RBF of Equation~\eqref{eq:rbf} at full widths of $0.8$ and $1.5$ pixel.
With the RBF painting at a width of $0.8$ pixel, the power spectrum matches the small-scale power of NGP at the percent level.}
\end{figure}

In Section~\ref{sec:fm-painting}, we introduced the width of the RBF as a tuning parameter.
Here, we measure the smoothing of each painting scheme and tune this width.
We paint one shell of the $2048^3$ simulation with the bilinear painting and with the RBF at full widths of $0.8$ and $1.5$ pixel, and compare each with NGP (Figure~\ref{fig:painting}).
We use NGP, the standard HEALPix binning (Section~\ref{sec:fm-painting}), as the reference, since NGP assigns each particle to a single pixel and thus introduces the least damping of the small scales.
A wider kernel damps the small scales more.
At $\ell = 1000$, the RBF at $1.5$ pixel is $6.5\%$ below NGP and the bilinear painting $2.8\%$ below.
An RBF kernel width of $0.8$ pixel provides a painted density whose angular power spectrum stays within $1\%$ of the NGP spectrum up to $\ell = 1000$, while remaining differentiable.

\subsection{Shell spacing}
\label{sec:results-spacing}

\begin{figure}[!htbp]
\centering
\includegraphics[width=\textwidth]{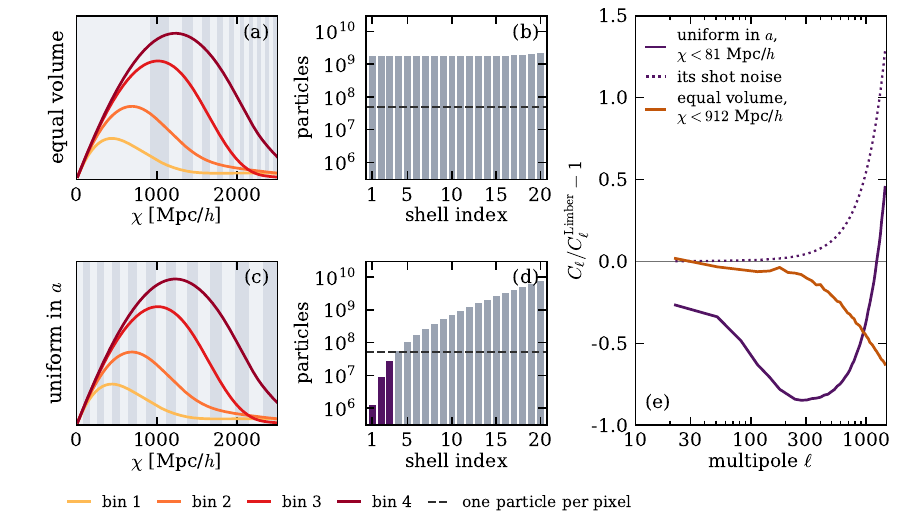}
\caption{\label{fig:spacing}Equal-volume spacing (upper row) against uniform scale-factor spacing (lower row), for two $20$-shell lightcones of the $4096^3$ simulation in the $5000\,{\rm Mpc}/h$ box, from the same initial conditions, drifted on the lightcone and painted at $N_{\rm side} = 2048$.
(a, c) Lensing kernels of the four DES~Y3 source bins, normalised to the peak of bin 4, over the shells.
(b, d) Number of particles in each shell, against one particle per pixel.
(e) Angular power spectrum of the innermost shell of each spacing over the Limber prediction for its number counts, minus one, in bandpowers of $32$ multipoles, with the shot-noise level of the innermost uniform scale-factor shell.
Equal volume gives every shell the same number of particles and removes the shot noise of the innermost shells.}
\end{figure}

In Section~\ref{sec:fm-spacing}, we introduced the equal-volume spacing, with a minimum width $\Delta\chi_{\min}$, as an alternative to uniform spacing laws, and in Section~\ref{sec:fm-drift} the drift on the lightcone for wide shells.
Here, we compare the equal-volume spacing with uniform scale-factor spacing, and choose the number of shells and the value of $\Delta\chi_{\min}$ for the simulations of Section~\ref{sec:results-kappa}.
Both lightcones have $20$ shells, are drifted on the lightcone, and are simulated at $4096^3$ from the same initial conditions (Figure~\ref{fig:spacing}).

Under uniform scale factor, the innermost shells are the thinnest of the lightcone, and the three innermost contain fewer particles than an $N_{\rm side} = 2048$ map has pixels.
The innermost shell, out to $81\,{\rm Mpc}/h$, contains $1.2 \times 10^6$ particles, so shot noise dominates its spectrum above $\ell \approx 500$.
Below this multipole, the shell is $60$ to $85\%$ below the Limber prediction, since the Nyquist multipole of a shell, $\ell_{\max} \approx \pi\chi/\Delta x$, is about $100$ at this distance.
Under equal volume, every shell contains at least $1.75 \times 10^9$ particles.
With $\Delta\chi_{\min} = 50\,{\rm Mpc}/h$, the innermost shell is a ball of radius $912\,{\rm Mpc}/h$, and its spectrum stays within $8\%$ of the Limber prediction up to $\ell \approx 300$.
The sources of the first source bin lie mostly inside this ball, so the lensing kernel of the first bin is sampled by a single shell.
Therefore, we keep the second and third bins for this analysis.

In Section~\ref{sec:fm-spacing}, we also described the trade-off between wide and thin shells.
In this work, we find that $20$ shells give the best trade-off for the second and third source bins.

\subsection{Tomographic convergence against CosmoGrid}
\label{sec:results-kappa}

In Sections~\ref{sec:results-steps} to~\ref{sec:results-spacing}, we calibrated each component of the simulation separately.
We now determine down to which scales the tomographic convergence of our fast differentiable simulation matches that of CosmoGridV1.

\begin{figure}[p]
\centering
\includegraphics[width=\textwidth]{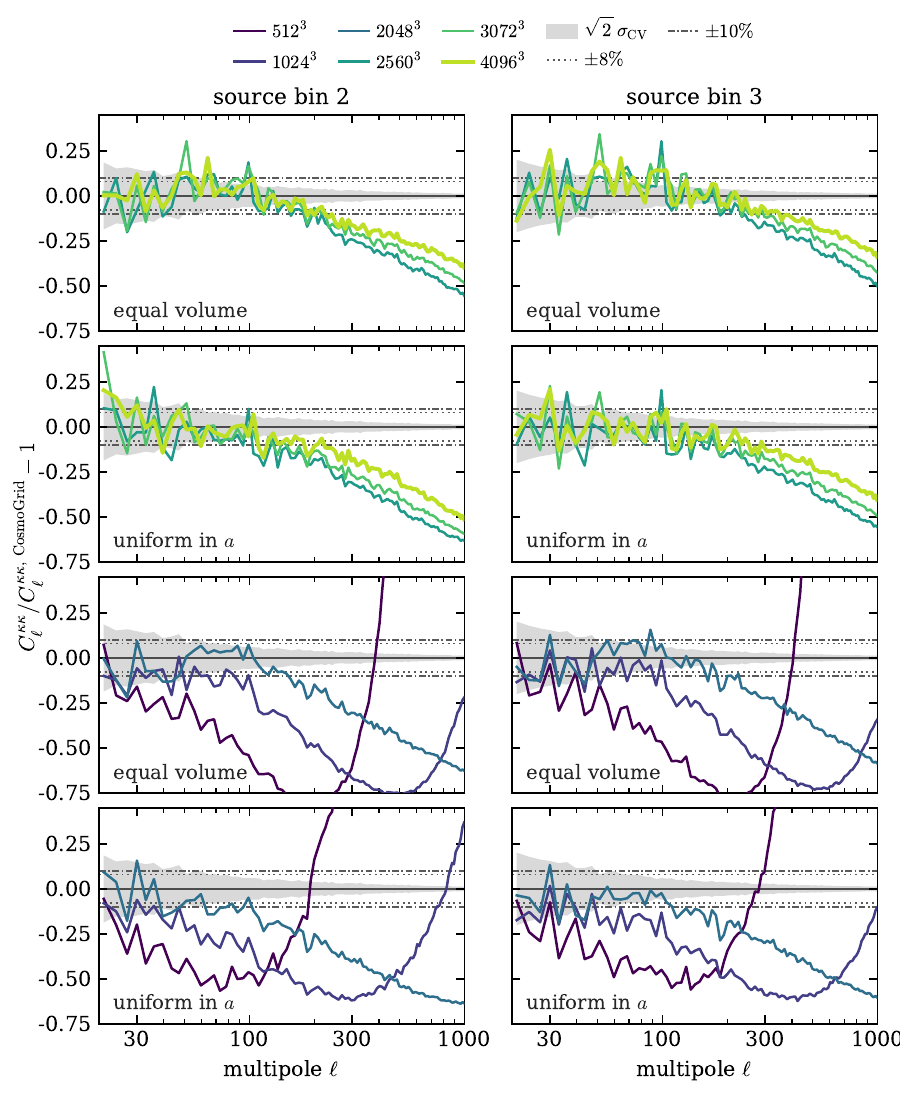}
\caption{\label{fig:kappa}Convergence power spectrum of the second (left column) and third (right column) DES~Y3 source bins over that of CosmoGrid, minus one, for the $5000\,{\rm Mpc}/h$ box simulated with BullFrog in $100$ steps on meshes from $512^3$ to $4096^3$.
The $20$ shells are drifted on the lightcone and painted at $N_{\rm side} = 2048$.
The rows alternate equal-volume and uniform scale-factor spacing, with the three finest meshes in the upper two rows and the three coarsest in the lower two.
The spectra are binned in $128$ bandpowers spaced in $\sqrt{\ell}$ over $8 \leq \ell \leq 1500$, and the grey band is $\sqrt2$ times the fractional scatter of $200$ fiducial CosmoGrid permutations in the same bandpowers, for two independent realisations.
The dotted and dash-dotted lines mark $\pm8\%$ and $\pm10\%$.
}
\end{figure}

To do this, we simulate the $5000\,{\rm Mpc}/h$ box with BullFrog on meshes from $512^3$ to $4096^3$, on $4$ to $512$ GPUs, with $20$ shells drifted on the lightcone.
We use both equal-volume and uniform scale-factor spacing (Table~\ref{tab:runs}).
We use $100$ steps, beyond the convergence of Section~\ref{sec:results-steps}, so that the step size does not affect the comparison.
The initial conditions differ between meshes, so every simulation is a realisation independent of CosmoGrid and of the other meshes.
At each mesh, both spacings start from the same initial conditions.
The ratio of two independent realisations scatters by $\sqrt2$ times the cosmic variance of one realisation, and we show this scatter as the grey band of Figure~\ref{fig:kappa}.
We compute the convergence of the second and third DES~Y3 source bins with the Born integral of Equation~\eqref{eq:born}.
We compare it with the convergence of the CosmoGrid simulation at the cosmology of Table~\ref{tab:cosmogrid}, computed from its published shells with the same Born integral, source distributions and pixelisation (Figure~\ref{fig:kappa}).

From $1024^3$ onwards, the convergence comes closer to CosmoGrid as we increase the resolution of the mesh, with both spacings.
At $512^3$, the shot noise of the near shells dominates.
On large scales and from $2560^3$ onwards, the relative difference between the uniform scale-factor simulations and CosmoGrid oscillates around zero, with an amplitude comparable to the scatter between two independent realisations (grey band), whereas the equal-volume simulations lie a few per cent above CosmoGrid below $\ell \approx 100$.
Averaging these oscillations requires running the simulation from several realisations of the initial density field, and in this work, we ran a single one due to the limited computing resources.
On small scales, the convergence of the $4096^3$ simulation with equal-volume spacing agrees with CosmoGrid to $8\%$ up to $\ell \approx 225$ in the second source bin and up to $\ell \approx 300$ in the third.
Up to these multipoles, the simulation reproduces CosmoGrid, an independent $N$-body simulation.
Therefore, these are the scales that can be used for a field-level analysis.
With uniform scale-factor spacing, the same agreement holds up to $\ell \approx 130$ and $\ell \approx 225$ in the second and third source bins, respectively.
The gain of the equal-volume spacing remains a few per cent at this resolution.
The agreement with CosmoGrid still improves between $3072^3$ and $4096^3$, so increasing the resolution of the mesh further would extend the validity of the simulation to smaller scales.
For the equal-volume spacing, we chose a fixed minimum width of $\Delta\chi_{\min} = 50\,{\rm Mpc}/h$ (Section~\ref{sec:results-spacing}), and in future work, we will also consider tuning this parameter, which determines the size of the innermost shell.
Appendix~\ref{app:hos} extends the comparison to the non-Gaussian structure of the convergence with a starlet decomposition.

\begin{table}[!htbp]
\centering
\small
\begin{tabular}{lclc}
\toprule
Parameter & Value & Parameter & Value \\
\midrule
$h$ & $0.6527$ & $w_0$ & $-0.9984$ \\
$\Omega_b$ & $0.04872$ & $w_a$ & $0$ \\
$\Omega_c$ & $0.2526$ & $n_s$ & $0.9949$ \\
$\Omega_k$ & $0$ & $\sigma_8$ & $0.8309$ \\
$\Omega_\nu$ & $0.001515$ & & \\
\bottomrule
\end{tabular}
\caption{\label{tab:cosmogrid}Cosmology of the CosmoGrid simulation \citep{Kacprzak2023} used as the reference in Section~\ref{sec:results-kappa}.
The parameters are the reduced Hubble constant $h$, the density parameters of baryons, cold dark matter, curvature and massive neutrinos, the dark-energy equation-of-state parameters $w_0$ and $w_a$, the scalar spectral index $n_s$, and the amplitude $\sigma_8$ of matter fluctuations on $8\,{\rm Mpc}/h$ scales.}
\end{table}

\section{Field-level reconstruction}
\label{sec:map}

In this section, we reconstruct the initial conditions of a mock universe and its convergence maps from noisy DES~Y3 convergence maps.
This reconstruction is a mass mapping at a fixed cosmology.
We maximise the posterior of the initial conditions on $32$ GPUs with the Adam optimiser \citep{Kingma2015} from \textsc{Optax} \citep{DeepMind2020}.
We compare the result with the joint Wiener filter of the same maps, the posterior mean of a Gaussian field with signal power $S_\ell$ and Gaussian noise power $N_\ell$, which suppresses each harmonic mode of the data by $S_\ell/(S_\ell + N_\ell)$ \citep{Jeffrey2018}.
In Section~\ref{sec:map-euclid}, we repeat this reconstruction with a Euclid-like setup, which has a higher galaxy density per square arcminute.

\subsection{Likelihood}
\label{sec:map-likelihood}

The forward model gives the convergence $\kappa_i(\hat{\bm n}; \bm\Omega, \bm\epsilon)$ of each tomographic bin $i$ in each direction $\hat{\bm n}$ on the sky.
At a fixed cosmology $\bm\Omega$, the posterior of the white noise $\bm\epsilon$ given the observed maps $\bm d$ is
\begin{equation}
  p(\bm\epsilon \,|\, \bm d, \bm\Omega) \propto \mathcal{L}(\bm d \,|\, \bm\epsilon, \bm\Omega)\, P(\bm\epsilon),
  \label{eq:posterior}
\end{equation}
where $P(\bm\epsilon)$ is the standard normal prior on the white noise.
We use a Gaussian likelihood on the pixels of the convergence maps,
\begin{equation}
  -\ln\mathcal{L}(\bm d \,|\, \bm\epsilon, \bm\Omega) = \sum_i \frac{\bigl\lVert \kappa_i(\bm\Omega, \bm\epsilon) - \bm d_i \bigr\rVert_2^2}{2\sigma_i^2} + {\rm const},
  \qquad
  \sigma_i = \frac{\sigma_e}{\sqrt{n_{{\rm gal},i}\,\Omega_{\rm pix}}},
  \label{eq:likelihood}
\end{equation}
where $\bm d_i$ is the observed map of bin $i$ and $\sigma_i$ is the shape noise per pixel.
The shape noise depends on the intrinsic ellipticity dispersion $\sigma_e$ per component, on the number density $n_{{\rm gal},i}$ of galaxies in bin $i$ per square arcminute, and on the pixel area $\Omega_{\rm pix}$ in square arcminutes.
For the DES~Y3 bins, $\sigma_e = 0.26$ and $n_{\rm gal} \approx 1.48$\,arcmin$^{-2}$ per bin.

The likelihood compares the maps pixel by pixel, so we apply the scale cut to the maps themselves.
We transform the simulated and observed maps to spherical harmonics and multiply their coefficients by a cosine taper to avoid ringing in real space,
\begin{equation}
  T_\ell =
  \begin{cases}
    1, & \ell \leq \ell_{\rm cut} - \ell_{\rm width}, \\[2pt]
    \tfrac12\bigl(1 + \cos\pi x\bigr), \quad x = \dfrac{\ell - (\ell_{\rm cut} - \ell_{\rm width})}{\ell_{\rm width}}, & \ell_{\rm cut} - \ell_{\rm width} < \ell < \ell_{\rm cut}, \\[6pt]
    0, & \ell \geq \ell_{\rm cut},
  \end{cases}
  \label{eq:taper}
\end{equation}
and transform them back to band-limited maps.
Here $\ell_{\rm cut}$ is the multipole above which the maps contain no power, and $\ell_{\rm width}$ is the width of the transition.
On real data, we would set $\ell_{\rm cut}$ from the comparison with CosmoGrid in Section~\ref{sec:results-kappa}, at $\ell \approx 225$ in the second bin and $\ell \approx 300$ in the third.

\subsection{Reconstruction of \texorpdfstring{$1200^3$}{1200^3} initial conditions}
\label{sec:map-run}

We generate the mock and the reconstruction with the same forward model.
In this forward model, we evolve the initial conditions with 2LPT in a $4595\,{\rm Mpc}/h$ box and paint the particles onto $22$ equal-volume shells out to $z = 1$, at the Planck 2018 cosmology \citep{Planck2020}.
We add the shape noise of Equation~\eqref{eq:likelihood} to the convergence maps of the second and third DES~Y3 source bins, and set $\ell_{\rm cut} = 700$ with $\ell_{\rm width} = 64$.
We reconstruct the initial conditions on a $1200^3$ mesh, with one particle per cell, from these two maps.

\begin{figure}[!htbp]
\centering
\includegraphics[width=\textwidth]{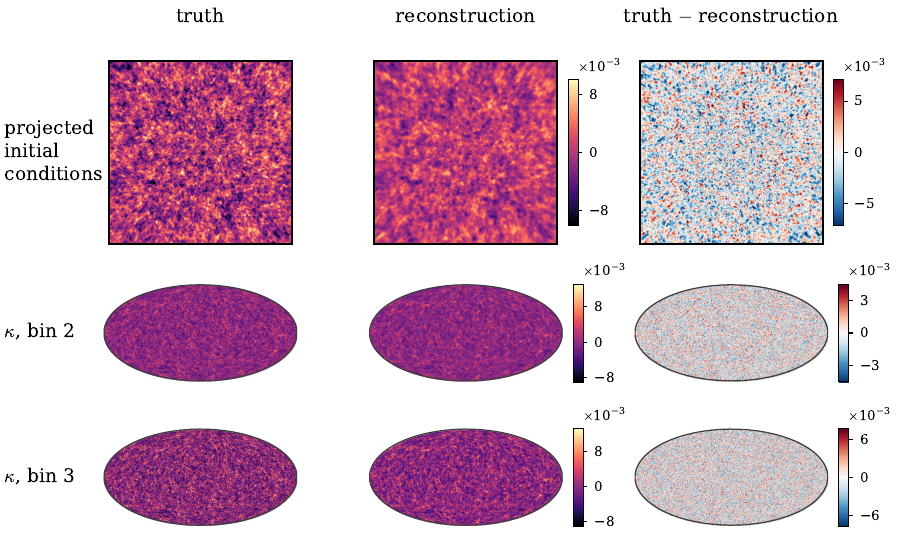}
\caption{\label{fig:map-maps}Truth (left), reconstruction (middle), and their difference (right) for the $1200^3$ mock with DES~Y3 shape noise, after $400$ steps of Adam.
The upper row shows the initial conditions projected on the sky with the lensing efficiency of each source bin and averaged over the two bins, for the directions from the observer at the centre of the box through one face.
The two lower rows show the convergence of the second and third source bins in Mollweide projection.
In each row, the truth and the reconstruction share one colour scale, set from the truth, and the difference has its own scale, symmetric about zero.
The reconstruction recovers the large-scale structure, and the residual contains the small scales.}
\end{figure}

\begin{figure}[!htbp]
\centering
\includegraphics[width=\textwidth]{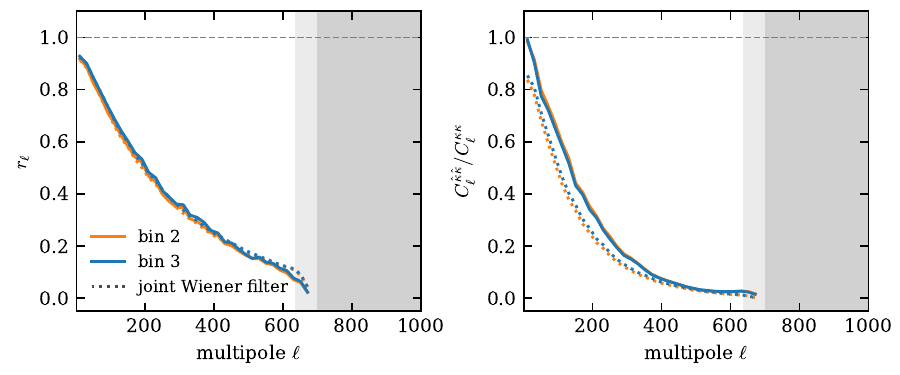}
\caption{\label{fig:map-spectra}Cross-correlation coefficient $r_\ell = C_\ell^{\hat\kappa\kappa}/\sqrt{C_\ell^{\hat\kappa\hat\kappa}C_\ell^{\kappa\kappa}}$ (left) and power ratio $C_\ell^{\hat\kappa\hat\kappa}/C_\ell^{\kappa\kappa}$ (right) of the reconstructed convergence $\hat\kappa$ with the true convergence $\kappa$, for the second and third source bins, against the joint Wiener filter of both bins, in bands of $20$ multipoles.
The shaded regions mark the taper of Equation~\eqref{eq:taper} and the multipoles beyond $\ell_{\rm cut} = 700$.
The cross-correlation coefficient of the reconstruction follows that of the joint Wiener filter over the whole band.}
\end{figure}

The reconstruction recovers the large-scale structure of the convergence and of the projected initial conditions, and the residual contains the small scales (Figure~\ref{fig:map-maps}).
Where the shape noise exceeds the signal, the prior dominates the posterior, and the reconstruction loses power (Figure~\ref{fig:map-spectra}, right).
The joint Wiener filter quantifies this limit for a linear reconstruction, with a cross-correlation coefficient of $\sqrt{S_\ell/(S_\ell + N_\ell)}$ with the truth.
The noise level therefore determines the range of scales recovered by any reconstruction.
The cross-correlation coefficient of our reconstruction with the truth follows that of the joint Wiener filter over the whole band (Figure~\ref{fig:map-spectra}, left).
Our reconstruction therefore reaches the limit imposed by the noise of DES~Y3.

\subsection{Reconstruction with a higher galaxy density}
\label{sec:map-euclid}

In Section~\ref{sec:map-run}, we showed that the noise level determines the range of scales recovered by the reconstruction.
A Stage~IV survey observes more galaxies per square arcminute, which lowers the shape noise per pixel.
We compare the reconstruction with the shape noise of DES~Y3 and with that of a Euclid-like survey, with the total galaxy density of $30$\,arcmin$^{-2}$ and the ellipticity dispersion of $0.30$ of Euclid \citep{Blanchard2020}, which give $n_{\rm gal} = 7.5$\,arcmin$^{-2}$ per bin and $\sigma_e = 0.21$ per component.
The shape noise per pixel of the Euclid-like survey is $0.36$ times that of DES~Y3.
We run this comparison on a single A100 GPU, with a $416^3$ mesh, maps at $N_{\rm side} = 256$ and $\ell_{\rm cut} = 188$.

\begin{figure}[!htbp]
\centering
\includegraphics[width=\textwidth]{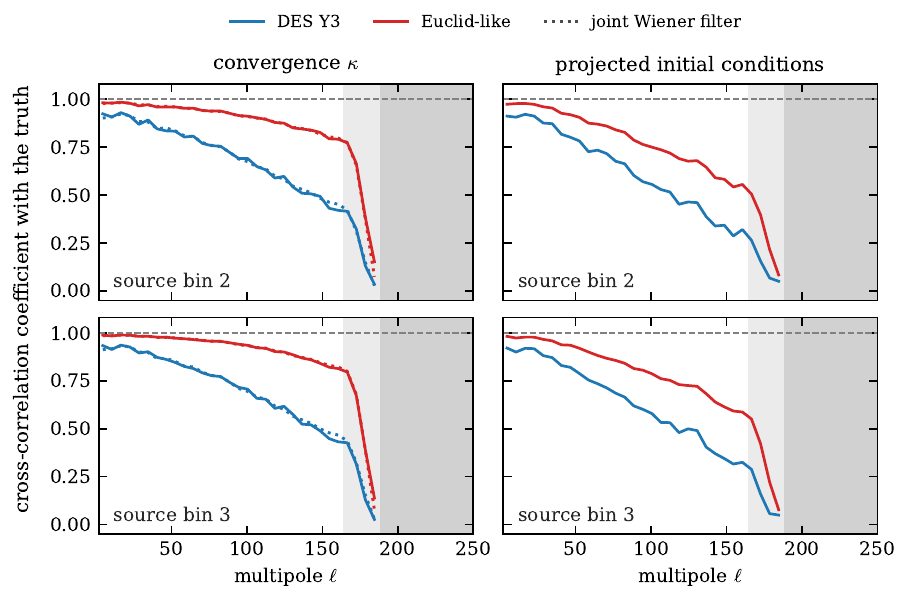}
\caption{\label{fig:map-euclid}Cross-correlation coefficient with the truth of the reconstructed convergence (left) and of the reconstructed initial conditions projected with the lensing efficiency of each bin (right), for the second (upper) and third (lower) source bins.
The $416^3$ mesh is reconstructed with DES~Y3 shape noise in $300$ steps of Adam and with Euclid-like shape noise in $400$ steps.
The left panels also show the joint Wiener filter of each survey.
The higher galaxy density of the Euclid-like survey improves the reconstruction on every scale.}
\end{figure}

With the Euclid-like noise, the reconstruction recovers the convergence and the initial conditions down to smaller scales (Figure~\ref{fig:map-euclid}).
Over $\ell \leq 164$, the cross-correlation coefficient of the convergence with the truth increases from about $0.72$ to $0.92$, and that of the projected initial conditions from about $0.64$ to $0.81$.
Each reconstruction follows the joint Wiener filter of its survey.
A higher galaxy density therefore improves the reconstruction on every scale of the band.

\section{Conclusions}
\label{sec:conclusions}

In this paper, we develop a differentiable forward model for Stage~IV cosmic shear, in which we evolve the initial density field with a particle mesh distributed over many GPUs, paint the lightcone onto spherical shells, and integrate the tomographic convergence in the Born approximation.
For the gradient of the maps with respect to the initial conditions, we provide two adjoint methods, and we simulate a full lightcone on a $4096^3$ mesh in under $80$\,s on $512$ GPUs.

We calibrated the numerical choices of the simulation, from the halo region of the distributed particle mesh to the painting and the spacing of the shells, and compared the resulting convergence with CosmoGrid, the suite of simulations used in the DES~Y3 simulation-based analysis.
The convergence of the second and third DES~Y3 source bins agrees with CosmoGrid, an independent $N$-body simulation, to $8\%$ up to $\ell \approx 225$ and $300$, respectively.
We leave the tuning of the minimum width of the equal-volume shells for future work.

As a demonstration, we reconstructed the initial conditions of a $1200^3$ mesh from DES~Y3-like convergence maps with a 2LPT version of the forward model.
The reconstruction follows the joint Wiener filter of the data, and with a Euclid-like galaxy density, the reconstruction improves on every scale.

The agreement with CosmoGrid improves with increasing resolution of the mesh, so with a higher resolution or a more accurate gravity solver, such as the multigrid or moving-mesh methods \citep{Horowitz2026}, the validity of the forward model could extend to smaller scales.
On these smaller scales, baryonic feedback can bias the cosmological constraints of Stage~IV surveys \citep{Tersenov2026}.
In future work, we will extend the forward model to include baryonic feedback and intrinsic alignment models at the field level \citep{Porqueres2023}.
Building on these developments, we will use MCLMC \citep{Robnik2022} to sample the cosmological parameters jointly with the initial conditions on real Stage~IV survey data.

\section*{Software and data release}

The forward model of this paper is implemented in \textsc{jax-fli}\footnote{\url{https://github.com/DifferentiableUniverseInitiative/jax-fli}}, built on \textsc{JaxPM}\footnote{\url{https://github.com/DifferentiableUniverseInitiative/JaxPM}}, \textsc{jaxDecomp}\footnote{\url{https://github.com/DifferentiableUniverseInitiative/jaxDecomp}} \citep{Kabalan2026}, and \textsc{jax-healpy}\footnote{\url{https://github.com/CMBSciPol/jax-healpy}} \citep{Chanial2026}.
Every experiment of this paper is documented online\footnote{\url{https://jax-fli.readthedocs.io/en/latest/5-experiments/README.html}}, and the outputs of these experiments are published in the HuggingFace datasets \nolinkurl{ASKabalan/jax-fli-experiments}, \nolinkurl{ASKabalan/jax-fli-scaling}, and \nolinkurl{ASKabalan/jax-fli-sampling}, which can be explored interactively\footnote{\url{https://askabalan-jax-fli-results.hf.space/}}.
Every simulation of this paper ran on the \textit{Jean Zay} supercomputer at IDRIS.

\acknowledgments

We thank Hugo Simon-Onfroy for help with Bayesian sampling, and Andreas Tersenov and Sacha Guerrini for useful discussions on summary statistics and the starlet $\ell_1$ norm.
We thank Rémi Lacroix for substantial help in completing this work.
This work was supported by the SciPol project (\url{https://scipol.in2p3.fr}), funded by the European Research Council (ERC) under the European Union's Horizon 2020 research and innovation program (Principal Investigator: Josquin Errard, Grant agreement No.~101044073).
This work was granted access to the HPC resources of IDRIS under the allocation AD011014949R2 made by GENCI.
NP is funded by the ERC Starting Grant OCAPi, 101220619.

\bibliographystyle{JHEP}
\bibliography{references}

\appendix

\section{Reverse adjoint}
\label{app:adjoint}

Algorithm~\ref{alg:adjoint} gives the constant-memory reverse adjoint of the lightcone described in Section~\ref{sec:grad-reverse}.

\begin{algorithm}[!htbp]
\begin{algorithmic}[1]
\Procedure{Forward}{$y_0,\ \theta,\ t_0,\ t_1<\dots<t_{N_{\rm s}},\ \Delta a$}
  \State $y \gets y_0$
  \For{$s = 1$ \textbf{to} $N_{\rm s}$}
    \State $a \gets t_{s-1}$
    \While{$a < t_s$}
      \State $a' \gets \min(a+\Delta a,\ t_s)$;\quad $y \gets \textit{step}(y,a,a';\theta)$;\quad $a \gets a'$
    \EndWhile
    \State $o_s \gets \textit{paint}(y,t_s;\theta)$
  \EndFor
  \State \textbf{return} $\{o_s\}_{s=1}^{N_{\rm s}},\ y_{N_{\rm s}} \gets y$
\EndProcedure
\vspace{4pt}
\Procedure{Backward}{$\{\bar o_s\}_{s=1}^{N_{\rm s}},\ y_{N_{\rm s}},\ \theta,\ t_0,\ t_1<\dots<t_{N_{\rm s}},\ \Delta a$}
  \State $\lambda \gets 0$;\quad $\bar\theta \gets 0$;\quad $y \gets y_{N_{\rm s}}$
  \For{$s = N_{\rm s}$ \textbf{down to} $1$}
    \State $\lambda \gets \lambda + \big(\partial\,\textit{paint}/\partial y\big)^{\!\top} \bar o_s$;\quad $\bar\theta \gets \bar\theta + \big(\partial\,\textit{paint}/\partial \theta\big)^{\!\top} \bar o_s$
    \For{each forward step $a \to a'$ of $(t_{s-1},t_s]$, \textbf{in reverse}}
      \State $y \gets \textit{step}^{-1}(y,a,a';\theta)$
      \State $\bar\theta \gets \bar\theta + \big(\partial\,\textit{step}/\partial \theta\big)^{\!\top} \lambda$;\quad $\lambda \gets \big(\partial\,\textit{step}/\partial y\big)^{\!\top} \lambda$
    \EndFor
  \EndFor
  \State \textbf{return} $\bar y_0 \gets \lambda,\ \bar\theta$
\EndProcedure
\end{algorithmic}
\caption{\label{alg:adjoint}The constant-memory reverse adjoint of the lightcone simulation.
\textsc{Forward} advances the state $y$, the particle displacements and momenta with the auxiliary state of the integrator, from $y_0$ under the cosmological and solver parameters $\theta$, and paints shell $s$ from the state reached at $t_s$.
$t_0$ is the start of the integration, $t_1 < \dots < t_{N_{\rm s}}$ are the scale factors at the centres of the shells, $\Delta a$ is the nominal step, and $N_{\rm s}$ is the number of shells, indexed by $s$ from the farthest shell to the nearest.
$\textit{step}$ is one reversible integrator step from $a$ to $a'$, with the last step before each shell shortened to end at $t_s$, and $\textit{paint}(y, t_s;\theta)$ writes shell $s$.
\textsc{Backward} returns the cotangents $\bar y_0 = \partial L/\partial y_0$ and $\bar\theta = \partial L/\partial \theta$ of a loss $L$, with $\bar o_s = \partial L/\partial o_s$ the cotangent of the painted map of shell $s$, $\lambda$ the running cotangent of the trajectory, and $(\partial\,\cdot\,/\partial\,\cdot)^{\!\top}$ a vector--Jacobian product.}
\end{algorithm}

\section{Higher-order statistics}
\label{app:hos}

\begin{figure}[!htbp]
\centering
\includegraphics[width=0.9\textwidth]{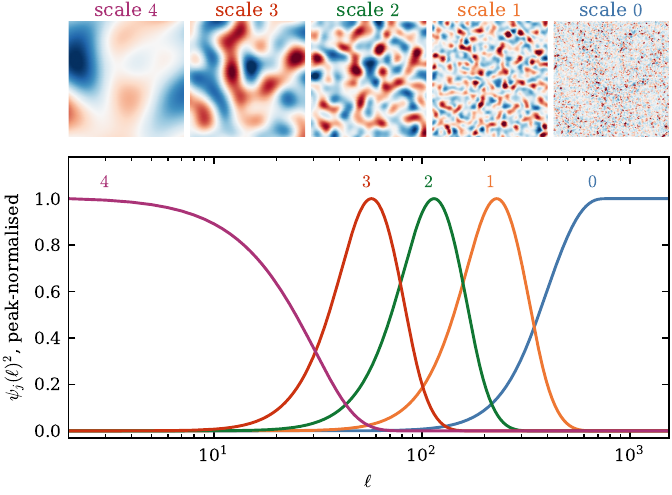}
\caption{\label{fig:starlet-response}Starlet decomposition of the convergence of the third source bin at $N_{\rm side} = 512$.
The upper row shows the coefficient maps over a $15^\circ$ field, from the finest scale ($0$) to the coarsest ($4$).
The lower row shows the squared multipole response of each scale, measured on a white-noise map.
Scale $0$ is a high-pass above $\ell \approx 700$, and scales $1$ to $3$ are band-passes peaking near $\ell = 228$, $114$, and $57$.}
\end{figure}

The power spectrum describes only the Gaussian part of the convergence.
To test its non-Gaussian structure, we compare the starlet $\ell_1$ norm \citep{Ajani2021} of our simulation with that of CosmoGrid.
The starlet transform \citep{Starck2007} decomposes a map into scales, each twice the angular size of the previous one (Figure~\ref{fig:starlet-response}).
At each scale $j$, we express the coefficients $w_j$ in signal to noise, $\nu = w_j/\sigma_j$, with $\sigma_j$ the standard deviation of the CosmoGrid coefficients, and sum $|\nu|$ in bins of $\nu$.

\begin{figure}[!htbp]
\centering
\includegraphics[width=\textwidth]{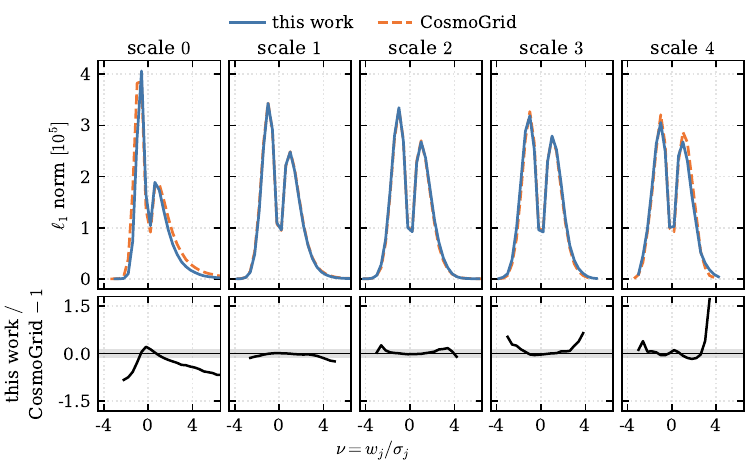}
\caption{\label{fig:starlet}Starlet $\ell_1$ norm of the convergence of the third source bin, binned in $\nu$ with the $\sigma_j$ of CosmoGrid, for the $4096^3$ equal-volume simulation of Section~\ref{sec:results-kappa} and for CosmoGrid, at the five scales of Figure~\ref{fig:starlet-response}.
The lower row gives the ratio to CosmoGrid, minus one.
The two agree within $4\%$ at the three coarsest scales, and our simulation has less weight in the tails at the finest scale.}
\end{figure}

For the third source bin of the $4096^3$ equal-volume simulation of Section~\ref{sec:results-kappa}, the $\ell_1$ norm agrees with CosmoGrid within $4\%$ at the three coarsest scales and within $2\%$ at scale $1$ (Figure~\ref{fig:starlet}).
At the finest scale, above $\ell \approx 700$, our simulation has about $17\%$ less weight in both tails, in line with the power deficit of Section~\ref{sec:results-kappa} at these multipoles.

\end{document}